\documentclass[fleqn,usenatbib]{mnras}

\usepackage{newtxtext,newtxmath}
\usepackage[T1]{fontenc}
\usepackage{graphicx}
\usepackage{booktabs}
\usepackage{amsmath}
\DeclareRobustCommand{\noopsort}[1]{}

\title[Birth radius trends of giant planets]{Birth radius trends of giant planets reflect the Galactic metallicity gradient}

\author[M. V. Kontiainen]{%
Mika V. Kontiainen$^{1}$\thanks{E-mail: mvk26@cam.ac.uk}\\
$^{1}$Institute of Astronomy, University of Cambridge, Madingley Road, Cambridge CB3 0HA, UK
}

\date{}
\pubyear{2026}

\begin{document}
\label{firstpage}
\pagerange{\pageref{firstpage}--\pageref{lastpage}}
\maketitle

\begin{abstract}
Recent studies suggest giant planet hosts formed in the inner Galactic disc before migrating outwards. Given the radial metallicity gradient, however, this could reflect either an intrinsic preference for metal-rich hosts or enhanced formation at higher inner disc surface densities, mimicking a planet--metallicity correlation. We test these hypotheses using homogeneous \textit{Gaia} DR4 data for 530 hot Jupiter (HJ), 103 \textit{TESS} warm Jupiter (WJ), and 482 astrometric cold Jupiter (CJ) hosts alongside 88\,720 field controls. Unmatched birth radii place HJ and CJ hosts 1.5 and 2.8\,kpc inwards of the field. However, matching controls in metallicity and effective temperature eliminates the HJ offset and nearly all the CJ offset, while guiding radii agree with the field at fixed metallicity and age. Since older stars at fixed metallicity formed further inwards, we also model occurrence against age, accounting for age uncertainties and selection. For WJs and CJs unaffected by tides, we find a flat inward gradient of $-2\pm9$ per cent per kpc, and injection tests exclude a proposed fivefold inner disc enhancement at $3.0\sigma$, primarily for super-Jupiters. On the other hand, hosts of short-period HJs appear younger and less evolved, broadly consistent with tidal decay, although age and radius remain degenerate and no kinematic trend is seen. Finally, anticorrelated GSP-Spec abundance errors induce an artificial $\alpha$-enhancement in metal-rich hosts, biasing $[\alpha/\mathrm{Fe}]$-dependent birth radii inwards by 0.1--0.4\,kpc. Our results suggest that giant planet birth radius trends reflect host metallicity and demographics rather than an intrinsic inner disc effect.
\end{abstract}


\section{Introduction}
The demographics of exoplanets observed in the solar neighbourhood are shaped by both the local conditions in the protoplanetary disc and the range of Galactic environments and epochs in which their host stars formed \citep{boettner_populating_2024, hallatt_formation_2025}. Stars migrate radially from their birthplaces across the Milky Way disc over Gyr time-scales, mainly through resonances with the Galactic bar and spiral arms \citep{sellwood_radial_2002, roskar_riding_2008, minchev_new_2010}. As a result, the local exoplanet sample comprises host stars born across a wide range of Galactocentric radii. Interpreting demographic trends in this mixed population therefore requires disentangling the effects of intrinsic host star composition from those of the Galactic birth environment.

One of the first population trends identified in exoplanet demographics was the observation that giant planets appear more prevalent around metal-rich stars \citep{gonzalez_stellar_1997, santos_metal-rich_2001, santos_spectroscopic_2004, fischer_planet-metallicity_2005, johnson_giant_2010, petigura_california-kepler_2018, osborn_investigating_2020}. Given that the local interstellar medium (ISM) is near- or slightly sub-solar in metallicity \citep{de_cia_large_2021, ritchey_distribution_2023}, more enriched stars in the solar neighbourhood are thought to have predominantly formed in the inner Galactic disc before migrating outwards \citep{roskar_riding_2008, schonrich_chemical_2009, kordopatis_rich_2015, frankel_measuring_2018, dantas_probing_2025, kordopatis_first_2025}. \citet{haywood_peculiarity_2008} and \citet{adibekyan_overabundance_2012} also showed that metal-poor giant planet hosts are systematically $\alpha$-enhanced and kinematically associated with the thick disc. \citet{haywood_correlation_2009} pointed out that the Galactic metallicity gradient allows this connection to be read in reverse: the planet--metallicity correlation would arise even with no intrinsic metallicity dependence if giant planet formation were enhanced by the higher gas surface density or other environmental conditions of the inner disc.

The same degeneracy applies in the opposite direction when interpreting stellar birth radii. Several recent studies have inferred that giant planet hosts formed at smaller Galactocentric radii than stars without detected planets \citep{teixeira_where_2025} or hosts of only rocky planets, implying larger outward migration \citep{garcia-delgado_probing_2026, dantas_galactic_2026}. Focusing on rocky planets and sub-Neptunes, \citet{chen_hostnon-host_2026} likewise found a tentative inner disc birth radius (mean $R_{\rm b}=4.6$\,kpc) for 17 hot Jupiter (HJ) hosts matched to field stars in age and mass, though not in $[\mathrm{Fe/H}]$. However, using injection tests, \citet{rampalli_disentangling_2025} showed that an intrinsic planet--metallicity correlation alone produces an inward shift in birth radii and outlined how to disentangle the two effects.

A similar question has arisen regarding the present-day kinematics of planet hosts. An apparent excess of HJs in local phase space overdensities was initially attributed to formation in dense birth environments \citep{winter_stellar_2020}. Later work linked this excess to host youth \citep{adibekyan_stellar_2021, mustill_hot_2022} and showed that it does not trace birth cluster density \citep{blaylock-squibbs_no_2024}. After correcting for differences in host age, mass, and metallicity, the excess is strongly diminished and at most marginally significant (\citealt{kontiainen_hot_2025}; see also \citealt{royle_little_2026}).

In this work, we use homogeneous \textit{Gaia} Data Release 4 (DR4) data \citep{gaia_collaboration_gaia_2026-1} to test whether the reported birth radius trends of giant planet hosts reflect a similar demographic effect or an additional dependence on birth environment. In order to separate the two effects, we compare hosts to field stars matched in metallicity and temperature, and model giant planet occurrence against stellar age at fixed metallicity, correcting for \textit{Gaia} age errors and survey selection. We also investigate whether anticorrelated \textit{Gaia} abundance errors create an artificial $\alpha$-enhancement in metal-rich hosts and thus bias $[\alpha/\mathrm{Fe}]$-dependent birth radii.

The paper is structured as follows. In Section~\ref{sec:methods}, we introduce our samples, occurrence model, and age-error calibration. We present our results in Section~\ref{sec:results} and discuss them in the context of Galactic archaeology and planet formation in Section~\ref{sec:discussion}. We conclude in Section~\ref{sec:conclusions} with a summary of our findings.

\section{Methods}\label{sec:methods}

\subsection{Birth radii at fixed metallicity and age}\label{sec:logic}
Under standard chemical evolution prescriptions, every star of metallicity $[\mathrm{Fe/H}]$ and age $\tau$ can be assigned a single birth radius,
\begin{equation}
R_{\rm b} \;=\; \frac{[\mathrm{Fe/H}] - [\mathrm{Fe/H}]_{\rm c}(\tau)}{\nabla[\mathrm{Fe/H}](\tau)},
\label{eq:rb}
\end{equation}
where $[\mathrm{Fe/H}]_{\rm c}(\tau)$ is the central metallicity and $\nabla[\mathrm{Fe/H}](\tau)$ is the radial metallicity gradient of the ISM a time $\tau$ ago \citep{minchev_estimating_2018, ratcliffe_unveiling_2023, lu_there_2024}. At fixed metallicity and age, equation~(\ref{eq:rb}) assigns every star the same birth radius, so $\Delta R_{\rm b}=0$ by construction. The net radial migration distance $R_{\rm g}-R_{\rm b}$ then varies solely through the guiding radius $R_{\rm g}$. When hosts are matched to field stars in $[\mathrm{Fe/H}]$ and $\tau$, we therefore test only whether hosts now orbit at different Galactocentric radii, independently of the prescription. Previous birth radius studies did not apply this joint control, either comparing unmatched samples \citep{teixeira_where_2025, garcia-delgado_probing_2026, dantas_galactic_2026} or matching in age and mass without $[\mathrm{Fe/H}]$ \citep{chen_hostnon-host_2026}. We choose not to adopt prescriptions using $[\alpha/\mathrm{Fe}]$ \citep[e.g.][]{rampalli_disentangling_2025}, as anticorrelated \textit{Gaia} abundance errors bias them inwards (Section~\ref{sec:alpha}).

As isochrones carry little age information for slowly evolving K dwarfs, observed \textit{Gaia} ages are heavily affected by measurement errors and the age prior (Section~\ref{sec:ageerr}, Fig.~\ref{fig:flame}, and Appendix~\ref{app:flame}). A narrow bin in measured age therefore tracks $T_{\rm eff}$ and mass rather than true age. In order to test the broader hypothesis of \citet{haywood_correlation_2009}, that giant planets form more efficiently in the inner disc at fixed metallicity, we model planet occurrence against age while propagating age errors. Because older stars of a given metallicity formed further inwards in the disc, an inner disc formation enhancement would leave hosts systematically older than field stars at fixed $[\mathrm{Fe/H}]$, whereas tidal inspiral removes older HJs and acts in the opposite direction.

\subsection{Occurrence model}\label{sec:framework}
To disentangle the role of intrinsic stellar composition from those of Galactic birthplace, tidal decay, and radial migration, we model the intrinsic giant planet occurrence rate $f$ around a star of mass $M_*$, metallicity $[\mathrm{Fe/H}]$, age $\tau$, birth radius $R_{\rm b}$, and guiding radius $R_{\rm g}$. Specifically, we parameterize $f$ in terms of four physical contributions governed by five free parameters: $\alpha$ and $\beta$ capture the dependence on host mass and metallicity, $\eta_R \equiv -\mathrm{d}\ln f / \mathrm{d}R_{\rm b}$ quantifies any radial occurrence gradient with birth radius, $\gamma$ describes exponential loss with age due to tidal inspiral in hot Jupiters, and $\kappa$ allows for a dependence on the net radial migration distance $R_{\rm g} - R_{\rm b}$. Combining these factors yields
\begin{equation}
f = \underbrace{f_0\,M_*^{\alpha}\,10^{\beta[\mathrm{Fe/H}]}}_{\rm composition}\;
\underbrace{\mathrm{e}^{-\eta_R(R_{\rm b}-R_0)}}_{\rm birth\ environment}\;
\underbrace{\mathrm{e}^{\gamma\tau}}_{\rm tides\ (HJ)}\;
\underbrace{\mathrm{e}^{\kappa(R_{\rm g}-R_{\rm b})}}_{\rm migration\ history},
\label{eq:law}
\end{equation}
where $R_0=8.2$\,kpc is the solar Galactocentric radius, so that the expected number of detected giant planets is $\mu = f\,\mathcal{C}$, with detection completeness $\mathcal{C}$ described in Section~\ref{sec:selection}. For each factor, we consider a benchmark prediction from the literature:
\begin{enumerate}
\item \textit{Composition.} Radial velocity (RV) surveys found $f\propto M_*^{1.0\pm0.3}\,10^{(1.2\pm0.2)[\mathrm{Fe/H}]}$ \citep{johnson_giant_2010}, while \citet{chen_evolution_2023} measured $10^{1.6[\mathrm{Fe/H}]}$ for HJs and $10^{1.1[\mathrm{Fe/H}]}$ for cold Jupiters (CJs). If $\alpha$-elements act purely through refractory disc solids \citep{asplund_chemical_2009, bitsch_influence_2020}, occurrence should rise $0.51$--$0.66$ times as steeply with $[\alpha/\mathrm{Fe}]$ as with $[\mathrm{Fe/H}]$ (Section~\ref{sec:alpha}).
\item \textit{Birth environment.} \citet{haywood_correlation_2009} linked an elevated giant planet rate of ${\approx}25\pm10$ per cent in the inner disc, compared to ${\approx}4$--$5$ per cent locally (see their section~4), to the Galactic molecular ring peaking $3$--$5$\,kpc inwards of the Sun. An illustrative fivefold increase over $\Delta R=4.2$\,kpc corresponds to a radial occurrence gradient $\eta_R = \ln(5)/\Delta R \approx 0.38\,\mathrm{kpc}^{-1}$ (spanning $\eta_R\approx 0.26$--$0.54\,\mathrm{kpc}^{-1}$ when varying their stated inner disc rate or radial offset individually). For an exponential disc with surface density $\Sigma(R)\propto\mathrm{e}^{-R/R_{\rm d}}$ and scale length $R_{\rm d}=2.6\pm0.5$\,kpc \citep{bland-hawthorn_galaxy_2016}, this is equivalent to $f\propto\Sigma(R_{\rm b})^\lambda$ with $\lambda = \eta_R R_{\rm d} \approx 1.0$. Parameterizing our fits in $\eta_R$ constrains any monotonic birth radius trend independently of $R_{\rm d}$ or inside-out disc growth.
\item \textit{Tides.} Hot Jupiters spiral into their host stars on Gyr time-scales \citep{hamer_hot_2019, barker_tidal_2020, tejada_arevalo_further_2021}, as directly observed in the decaying orbit of WASP-12b \citep{yee_orbit_2019}. \citet{chen_evolution_2023} measured $\gamma=-0.20\pm0.06$ and $+0.02\pm0.03$\,Gyr$^{-1}$ for HJs and CJs, respectively \citep[see also][]{miyazaki_evidence_2023, banerjee_host-star_2024, swastik_age_2024}, while \citet{chen_origin_2026} found that the HJ decline steepens beyond ${\sim}2$\,Gyr due to a mix of early- and late-arriving systems. Warm Jupiters (WJs) and CJs, hereafter long-period giants, orbit too far out for tidal decay and therefore isolate the dependence on birth environment.
\item \textit{Migration history.} Corotation churning shifts stellar guiding radii without strongly heating their orbits \citep{sellwood_radial_2002, schonrich_chemical_2009, frankel_keeping_2020, kordopatis_first_2025}. For a local stellar density of $0.1$\,pc$^{-3}$, scaled inwards with $R_{\rm d}=2.6$\,kpc, and a relative speed of 40\,km\,s$^{-1}$, we estimate the probability of a field flyby within 30\,au over 5\,Gyr to be 0.14 per cent at $R_0=8.2$\,kpc and 0.7 per cent at 4\,kpc. Such encounters are too rare to disrupt many planetary systems even in the inner disc, and we therefore expect $\kappa=0$.
\end{enumerate}

In logarithmic form, equation~(\ref{eq:law}) becomes a linear model for the detected rate $\mu=f\,\mathcal{C}$ that can be fitted by Poisson regression. Absorbing the constant $\eta_R R_0$ into the normalization yields
\begin{equation}
\begin{split}
\ln\mu &= \mathrm{const} + \alpha\ln M_* + (\beta\ln 10)[\mathrm{Fe/H}] \\
&\quad - (\eta_R+\kappa)R_{\rm b}([\mathrm{Fe/H}],\tau) + \gamma\tau + \kappa R_{\rm g} + \ln\mathcal{C}.
\end{split}
\label{eq:loglaw}
\end{equation}
At fixed $[\mathrm{Fe/H}]$, $R_{\rm b}$ decreases with stellar age, with a mean slope of $\mathrm{d}R_{\rm b}/\mathrm{d}\tau=-0.55$\,kpc\,Gyr$^{-1}$ for our CJ hosts under Table~\ref{tab:lu24}. From long-period giants, we measure both the true-age slope $\mathrm{d}\ln f/\mathrm{d}\tau_{\rm true}$, which is independent of the birth radius model, and the radial gradient $\eta_R$, while we measure $\gamma$ from HJs. Near the solar circle, the net radial excursion can be decomposed into $R_{\rm g} - R_{\rm b} = (R_0 - R_{\rm b}) + (R_{\rm g} - R_0)$. At fixed $([\mathrm{Fe/H}], \tau)$, epicyclic blurring, whereby stars on eccentric orbits with guiding radii spanning $R_{\rm g} - R_0 \sim \pm 1$\,kpc pass through the solar neighbourhood, is constrained directly by $\kappa$. On the other hand, multi-kpc radial churning ($R_0 - R_{\rm b} \approx 2$--$4$\,kpc) is degenerate with $\eta_R$ through the combined coefficient $-(\eta_R + \kappa) R_{\rm b}$. Motivated by the low stellar flyby rates estimated above, we fix $\kappa = 0$ in our baseline fits. We also fit $\eta_R$ and $\kappa$ jointly in Section~\ref{sec:birthplace} to test whether migration-dependent planet loss could mask an inner disc enhancement.

\subsection{Samples and birth radii}\label{sec:samples}
\textit{Gaia} DR4 includes calibrated $[\mathrm{M/H}]$ and $[\alpha/\mathrm{Fe}]$ from Radial Velocity Spectrometer (RVS) spectra via GSP-Spec (General Stellar Parametrizer from Spectroscopy; \citealt{palicio_gaia_2026}), stellar ages and masses from the FLAME pipeline (Final Luminosity Age Mass Estimator; \citealt{creevey_gaia_2026, creevey_stellar_2026}), RVS radial velocities, and six-dimensional phase space coordinates. Alongside the first large astrometric CJ catalogue \citep{gaia_collaboration_gaia_2026-2, gaia_collaboration_gaia_2026}, this allows us to extend earlier DR3 host compilations \citep{de_laverny_gaia_2025} by incorporating inferred birth radii and matched field controls. All hosts and field controls satisfy $T_{\rm eff}=4500$--7000\,K and $\log g>3.9$. We also require non-null calibrated GSP-Spec $[\mathrm{M/H}]$ and $[\alpha/\mathrm{Fe}]$, an RVS radial velocity, and a FLAME age derived from \textit{Gaia} BP/RP spectrophotometry (hereafter FLAME age), based on BaSTI isochrones \citep{hidalgo_updated_2018}. We use calibrated GSP-Spec $[\mathrm{M/H}]$ directly as $[\mathrm{Fe/H}]$ in equation~(\ref{eq:rb}). As shown in Appendix~\ref{app:metal}, $[\mathrm{M/H}]$ closely tracks spectroscopic $[\mathrm{Fe/H}]$ on the GALAH scale with no significant age drift, while the $-0.059$-dex zero-point offset used in Section~\ref{sec:migrator} cancels in matched comparisons and shifts the observed $\eta_R$ by only $+0.001\,\mathrm{kpc}^{-1}$.

Using these uniform cuts, we assemble three giant planet host samples, the selection criteria of which are summarized in Table~\ref{tab:cuts}:
\begin{itemize}
\item \textit{Hot Jupiters ($n=530$).} We combine 421 confirmed transiting HJs from the NASA Exoplanet Archive with 284 \textit{TESS} Objects of Interest (TOIs), excluding known false positives and false alarms, with 175 overlapping stars counted once. In occurrence fits, confirmed \textit{TESS} planets receive full weight while unconfirmed candidates are weighted by the resolved-TOI planet confirmation rate. We cross-check HJ results against the confirmed sample, to guard against the 7--11 per cent TOI false-positive rate, and the bright \textit{TESS} $T<10.5$ subset of 98 TOIs, which is less affected by RV-confirmation biases.
\item \textit{TESS warm Jupiters ($n=103$).} This sample comprises all-sky \textit{TESS} TOIs with no overlap with DR4 CJs, rather than archival confirmed WJs drawn from heterogeneous \textit{Kepler} and \textit{K2} footprints. The 63 unconfirmed candidates are weighted as above to limit eclipsing-binary contamination, giving an effective sample of 74.2 planets. Tests varying the TOI weighting or restricting to confirmed WJs give nearly identical joint bounds (Appendix~\ref{app:robust}).
\item \textit{Gaia DR4 cold Jupiters ($n=482$).} From the DR4 exoplanet candidate catalogue \citep{gaia_collaboration_gaia_2026-2, gaia_collaboration_gaia_2026}, we select astrometric candidates with companion masses below $13\,\mathrm{M_J}$ and a non-null exoplanet probability $\mathcal{P}_{\rm exo}$, matching the period range and volume searched by the DR4 pipeline (Table~\ref{tab:cuts}). Defining mass subsets via the midpoint $M_2$ of \textit{Gaia}'s reported lower and upper mass bounds, we find the sample to be dominated by massive giants (median $M_2=7.0\,\mathrm{M_J}$, compared to $5.7\,\mathrm{M_J}$ for the lower bound), with 125 companions below $5\,\mathrm{M_J}$ and 302 below $8\,\mathrm{M_J}$. Nearly all selected hosts (478) have $\mathcal{P}_{\rm exo}>0.5$, corresponding to a mean luminous-companion contamination of $\langle 1-\mathcal{P}_{\rm exo}\rangle=1.6$ per cent, while our $T_{\rm eff}$ and $\log g$ cuts remove pre-main-sequence binary contaminants. The sample consists predominantly of primary \texttt{Orbital} solutions with astrometric significance $\ge5$ (416 hosts), supplemented by 59 \texttt{OrbitalAlternative} and seven \texttt{OrbitalPoorlyConstrained} solutions. We omit both the \texttt{strict\_sample} flag of \citet{gaia_collaboration_gaia_2026-2}, which applies only to \texttt{OrbitalAlternative} and multi-planet solutions, and a single-star renormalized unit weight error ($\mathrm{RUWE}$) cut, as DR4 replaces the single-star astrometric fit with an orbital solution for almost all CJ hosts. Sensitivity tests on $\mathcal{P}_{\rm exo}$, \texttt{Orbital}-only subsets, $\mathrm{RUWE}$, and elevated contamination levels are presented in Section~\ref{sec:limitations} and Appendix~\ref{app:robust}.
\end{itemize}

Each host sample is paired with random \textit{Gaia} DR4 field stars, excluding all planet hosts, drawn from the same sky, distance, and magnitude domain and passing identical cuts with $\mathrm{RUWE}<1.4$. This results in 88\,720 unique field stars (Table~\ref{tab:samples}). Guiding radii $R_{\rm g}$ and vertical actions $J_z$ are computed with \textsc{galpy} \citep{bovy_galpy_2015} in the \citet{mcmillan_mass_2017} potential using the St\"ackel approximation.

To assign birth radii via equation~(\ref{eq:rb}), we adopt the empirical method of \citet{lu_there_2024}, who reconstructed $[\mathrm{Fe/H}]_{\rm c}(\tau)$ and $\nabla[\mathrm{Fe/H}](\tau)$ from LAMOST subgiants by linking the radial metallicity gradient at each epoch to the observed metallicity dispersion of mono-age stars. We recalibrate this relation on 100\,508 GALAH DR4 \citep{buder_galah_2025} subgiants (signal-to-noise ratio $\mathrm{S/N}>40$, $\log g=3.5$--4.1, $T_{\rm eff}=5300$--6400\,K) so that it lies on the GALAH metallicity scale. In this recalibration, $[\mathrm{Fe/H}]_{\rm c}(\tau)$ tracks the monotonic 98th-percentile upper envelope, in close agreement with \citet{lu_there_2024} at the present day. Meanwhile, $\nabla[\mathrm{Fe/H}](\tau)$ scales linearly with the metallicity dispersion from $-0.07$\,dex\,kpc$^{-1}$ today to $-0.15$\,dex\,kpc$^{-1}$ at 8.25\,Gyr ago, and the zero point places the median birth radius of 1.5--2.5\,Gyr subgiants at $R_0=8.2$\,kpc (Table~\ref{tab:lu24}). We leave $R_{\rm b}$ unclipped in our baseline fits to avoid distorting $[\mathrm{M/H}]$ measurement scatter for the four CJ hosts and 134 CJ controls with $R_{\rm b}<0$, and confirm in Appendix~\ref{app:robust} that excluding these stars or imposing an inner bar floor at $R_{\rm b}\ge3$\,kpc gives consistent bounds.

\begin{table*}
\centering
\caption{Selection criteria of the giant planet host samples, applied in addition to the uniform cuts described in Section~\ref{sec:samples}. Here $T$ and $G$ are the \textit{TESS} and \textit{Gaia} apparent magnitudes, and the candidate weight is applied to unconfirmed TOIs in the occurrence fits. For DR4 CJs, the mass limit applies to \textit{Gaia}'s dark-companion mass estimate (Section~\ref{sec:samples}). Dashes mark criteria that are not applied. The median orbital periods of the confirmed HJ, \textit{TESS} WJ, and DR4 CJ samples are $3.55$, $18.2$, and $1287$\,d, respectively.}
\label{tab:cuts}
\begin{tabular}{@{}lcccc@{}}
\toprule
 & Confirmed HJ & \textit{TESS} HJ & \textit{TESS} WJ & DR4 CJ \\
\midrule
Number of hosts & 421 & 284 & 103 & 482 \\
Orbital period & $<10$\,d & $<10$\,d & $\ge10$\,d & $\ge300$\,d \\
Planet radius or mass & $>6.7\,\mathrm{R}_\oplus$ & $6.7$--$22\,\mathrm{R}_\oplus$ & $6.7$--$22\,\mathrm{R}_\oplus$ & $<13\,\mathrm{M_J}$ \\
Magnitude & -- & $T<11.5$ & $T<11.5$ & $G<13$ \\
Distance & -- & -- & -- & $<200$\,pc \\
Host radius & -- & $<1.8\,\mathrm{R}_\odot$ & $<1.8\,\mathrm{R}_\odot$ & -- \\
$\mathrm{RUWE}$ & -- & $<1.4$ & $<1.4$ & -- \\
Candidate weight & -- & $0.47$ & $0.54$ & -- \\
\bottomrule
\end{tabular}
\end{table*}

\begin{table*}
\centering
\caption{Baseline properties of the HJ, \textit{TESS} WJ ($P\ge10$\,d, $T<11.5$), DR4 CJ ($P\ge300$\,d), and combined field samples, reported as medians with offsets to the 16th and 84th percentiles. Occurrence fits use survey-matched field controls: 42\,690 stars for confirmed HJs, 21\,156 for \textit{TESS} ($T<11.5$, of which 19\,083 have $R_*<1.8\,\mathrm{R}_\odot$ for WJs), and 42\,389 for DR4 CJs ($\log g_{\rm est}>4.25$).}
\label{tab:samples}
\setlength\tabcolsep{4pt}
\begin{tabular}{@{}lrccccccc@{}}
\toprule
Sample & $N$ & $[\mathrm{Fe/H}]$ & Age & $M_*$ & $T_{\rm eff}$ & $d$ & $R_{\rm g}$ & $R_{\rm b}$ \\
 & & (dex) & (Gyr) & ($\mathrm{M}_\odot$) & (K) & (pc) & (kpc) & (kpc) \\
\midrule
HJ & 530 & $+0.14^{+0.22}_{-0.26}$ & $4.40^{+2.86}_{-1.80}$ & $1.14^{+0.15}_{-0.18}$ & $5982^{+424}_{-535}$ & $305^{+193}_{-143}$ & $7.95^{+0.68}_{-0.82}$ & $4.60^{+4.36}_{-2.90}$ \\[3pt]
\textit{TESS} WJ ($P\ge10$\,d) & 103 & $+0.06^{+0.22}_{-0.23}$ & $3.91^{+2.51}_{-1.51}$ & $1.17^{+0.13}_{-0.13}$ & $6161^{+409}_{-473}$ & $243^{+115}_{-91}$ & $7.99^{+0.60}_{-0.71}$ & $5.88^{+3.66}_{-3.34}$ \\[3pt]
CJ ($P\ge300$\,d) & 482 & $+0.16^{+0.18}_{-0.20}$ & $5.91^{+1.81}_{-2.03}$ & $0.89^{+0.14}_{-0.07}$ & $5132^{+557}_{-421}$ & $129^{+44}_{-50}$ & $7.91^{+0.55}_{-0.88}$ & $3.43^{+2.63}_{-1.59}$ \\[3pt]
Combined field & 88\,720 & $-0.04^{+0.24}_{-0.25}$ & $4.69^{+2.57}_{-1.93}$ & $1.03^{+0.21}_{-0.20}$ & $5836^{+522}_{-811}$ & $186^{+289}_{-63}$ & $8.01^{+0.72}_{-0.90}$ & $6.16^{+4.14}_{-2.98}$ \\
\bottomrule
\end{tabular}
\end{table*}

\subsection{Selection and fitting}\label{sec:selection}
For matched host-minus-field comparisons, we reweight the combined unique field on to each host sample in three stages: in $[\mathrm{Fe/H}]$ alone using 0.05-dex bins over $-0.6$ to $+0.5$, in $[\mathrm{Fe/H}]$ with $T_{\rm eff}$ or $M_*$ without using stellar ages, and jointly in $[\mathrm{Fe/H}]$ and FLAME age in nine bins over 0--14\,Gyr. Uncertainties are estimated from 300 bootstrap resamples drawn with replacement.

For occurrence tests, we fit the expected number of detected planets $\mu = f\,\mathcal{C}$ with $\mathcal{C}$ held fixed and $f_0$, $\alpha$, and $\beta$ left free. As hosts make up only ${\sim}1$ per cent of each combined host and control sample, the number of detections closely follows Poisson statistics. We compute robust Huber--White standard errors, allowing for slightly more scatter than a pure Poisson process. To combine the non-overlapping CJ and \textit{TESS} WJ samples, we fit both simultaneously, with separate normalization, mass, and metallicity parameters for each survey and either a shared true-age slope $\mathrm{d}\ln f/\mathrm{d}\tau$ or a shared radial gradient $\eta_R$ fitted directly against $R_{\rm b}([\mathrm{Fe/H}],\tau)$. Our baseline long-period fits fix $\kappa=0$ (Section~\ref{sec:framework}).

We model detection completeness $\mathcal{C}$ and evolutionary-state selection separately for each survey, and refer to the joint fit of DR4 CJs and \textit{TESS} WJs including the corrections described below as our selection-corrected model:
\begin{itemize}
\item \textit{Hot Jupiters.} We take $\mathcal{C}$ as the geometric transit probability $0.9(R_*+R_{\rm p})/a$ for $R_{\rm p}=1.2\,\mathrm{R_J}$, averaged over $P=0.9$--$10$\,d, given that bright-star \textit{TESS} detection is 97--98 per cent complete \citep{beleznay_exploring_2022}. We obtain the same fit at a single fiducial period, as the constant factor is absorbed into $f_0$.
\item \textit{TESS warm Jupiters.} The probability of observing at least two transits at $P\ge10$\,d depends on \textit{TESS} sector overlap, which increases with ecliptic latitude $|\beta_{\rm ecl}|$ such that the host-to-control ratio rises by a factor of $3.1$ above $|\beta_{\rm ecl}|=72^\circ$. We therefore multiply the geometric transit probability by a multi-transit window function $W_{\rm TESS}(|\beta_{\rm ecl}|)$, averaged over three observing cycles and log-uniform periods of $P=10$--$40$\,d. Extended windows and empirical $|\beta_{\rm ecl}|$ matching are tested in Appendix~\ref{app:robust}. As transit depth scales as $(R_{\rm p}/R_*)^2$ and can disfavour larger, evolved stars \citep{zhou_two_2019, beleznay_exploring_2022, cui_demographics_2026}, we also include the photometric surface gravity $\log g_{\rm est}$ in the WJ fits as a precaution.\footnote{We estimate $R_*$ from $M_G$ and $T_{\rm eff}$ anchored to $M_{G,\odot}=4.67$ assuming no bolometric correction and negligible extinction ($A_G\lesssim 0.1$--$0.2$\,mag at our sample distances; \citealt{green_3d_2019}), defining $\log g_{\rm est}=\log_{10}(M_{\rm FLAME}/R_*^2)+4.438$ in solar units. Any $T_{\rm eff}$-dependent bolometric offset is absorbed by our mass and temperature terms, while photometric $\log g_{\rm est}$ avoids both coupling to FLAME's age prior and GSP-Spec $\log g$--$[\mathrm{M/H}]$ error correlations and provides uniform coverage.}
\item \textit{Gaia DR4 cold Jupiters.} Given that DR4 has no official astrometric selection function \citep{sahlmann_gaia_2026, gaia_collaboration_gaia_2026}, we adopt the empirical detection envelope defined on \texttt{OrbitalAlternative} solutions by \citet{gaia_collaboration_gaia_2026-2} as an approximate completeness model for our predominantly \texttt{Orbital} sample. Specifically, we require the astrometric signature $a_0$ to satisfy $a_0/\sigma(G)>4.5$ for $P<1200$\,d and ${>}4.5(P/1200\,{\rm d})^2$ at longer periods. This reproduces the fall-off in sensitivity seen beyond the 66-month mission baseline, and we test both threshold scalings and \texttt{Orbital}-only subsets in Appendix~\ref{app:robust}. We evaluate the resulting completeness $\mathcal{C}$ using median DR4 parallax errors $\sigma(G)$ \citep{hernandez_gaia_2026}, log-uniform periods over 300--3000\,d, and the \citet{cumming_keck_2008} planet mass function $\mathrm{d}N/\mathrm{d}\ln m\propto m^{-0.31}$ over 0.3--13\,$\mathrm{M_J}$, in line with RV giant planet demographics \citep{wittenmyer_cool_2020, fulton_california_2021}.

All CJ hosts lie on the main sequence with $\log g_{\rm est}>4.25$ and $R_*<1.36\,\mathrm{R}_\odot$. To control for photometric vetting above the main sequence in \textit{Gaia}'s astrometric pipeline, we define the absolute $G$-magnitude offset from the main sequence, $\Delta M_G = M_G - M_{G,{\rm MS}}(G_{\rm BP}-G_{\rm RP})$, using a seventh-order polynomial ridge in \textit{Gaia} colour (so that stars brighter than the ridge have $\Delta M_G<0$). Above 5700\,K, vetting tightens near the main-sequence turn-off \citep{gaia_collaboration_gaia_2026-2, gaia_collaboration_gaia_2026} and removes older, brighter stars, inducing a steep negative age slope. Below 5700\,K, vetting of unresolved photometric binaries also depletes hosts lying well above the main sequence, and we quantify both effects in Section~\ref{sec:birthplace} and Appendix~\ref{app:robust}. The CJ fits therefore restrict controls to $\log g_{\rm est}>4.25$ and include both $\Delta M_G$ and a piecewise-linear term above 5700\,K, $\max(0,T_{\rm eff}-5700\,\mathrm{K})$.
\end{itemize}

\subsection{Age-error correction and injection tests}\label{sec:ageerr}
Measurement uncertainties in FLAME stellar ages systematically attenuate any underlying trend with stellar age, and consequently with inferred birth radius. To account for this effect, we first quantify the degree of attenuation using three independent benchmarks (Fig.~\ref{fig:flame} and Appendix~\ref{app:flame}), parameterized via the forward age-calibration slope $k_{\rm fwd}=\mathrm{d}\tau_{\rm true}/\mathrm{d}\tau_{\rm FLAME}$ at fixed $([\mathrm{Fe/H}],\ln M_*)$, which equals unity in the absence of bias. Two competing effects govern $k_{\rm fwd}$. In cool K dwarfs, isochrones carry little age information, so stars with widely differing FLAME ages share similar true ages on average, and this regression dilution drives $k_{\rm fwd}$ well below unity. On the other hand, the age prior adopted by FLAME pulls uncertain estimates towards typical field ages, compressing the observed age distribution and pushing $k_{\rm fwd}$ above unity. Our forward calibration accounts for both effects simultaneously. Specifically, we adopt a monotonic baseline for $k_{\rm fwd}$ calibrated against GALAH DR4 $[\mathrm{Y/Mg}]$ chemical clocks, rising from $0.31$ in K dwarfs to $0.94$ in F dwarfs, which we cross-check against DR4 vertical kinematics and \textit{Kepler} asteroseismology \citep{silva_aguirre_ages_2015, silva_aguirre_standing_2017, serenelli_first_2017}.

In each injection test, we draw true stellar ages from
\begin{equation}
\tau_{\rm true} = \mu_X + k_{\rm fwd}(T_{\rm eff})\,(\tau_{\rm FLAME} - \mu_X) + \sigma_{\rm cond}(T_{\rm eff})\,\varepsilon,
\label{eq:age_err}
\end{equation}
where $\mu_X$ is the mean FLAME age of field stars at the same stellar parameters $X=(T_{\rm eff},[\mathrm{Fe/H}],M_*)$, $\sigma_{\rm cond}(T_{\rm eff})$ is the remaining age scatter at fixed FLAME age, and $\varepsilon$ is a standard normal random draw. We calibrate $\sigma_{\rm cond}(T_{\rm eff})$ so that drawn true ages match the dispersion of GALAH subgiants and \textit{Kepler} dwarfs (Appendix~\ref{app:flame}).

To evaluate how strongly the illustrative inner disc gradient of \citet{haywood_correlation_2009} ($\eta_R=0.38\,\mathrm{kpc}^{-1}$) is constrained by our data, we inject synthetic planets following this gradient into the control sample and refit them using observed FLAME ages alongside the $\Delta M_G$ and $\log g_{\rm est}$ selection terms. This procedure ensures that any partial absorption of an intrinsic age trend by the selection controls is captured self-consistently in the recovered mean $\eta_{R,{\rm rec}}(0.38)$ and scatter $\sigma_{\rm rec}(0.38)$. We express the exclusion significance in units of this injection scatter as $Z\equiv[\eta_{R,{\rm rec}}(0.38)-\eta_{R,{\rm obs}}]/\sigma_{\rm rec}(0.38)$. Separately, we derive one-sided 95 per cent upper limits $\eta_{R,95}$ by correcting $\eta_{R,{\rm obs}}$ for age-error attenuation using the linear response of the synthetic injections (Appendix~\ref{app:robust}).

\begin{figure*}
\centering
\includegraphics[width=\textwidth]{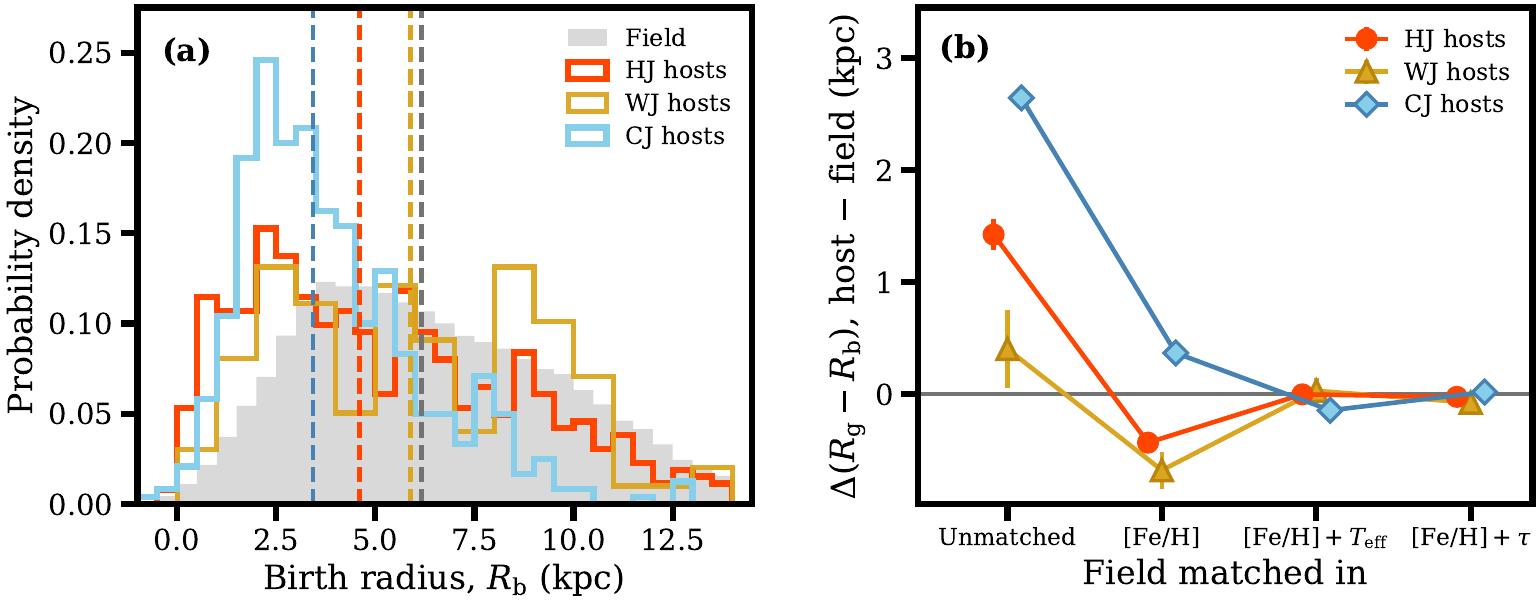}
\caption{(a) Birth radius distributions from equation~(\ref{eq:rb}) for HJ, \textit{TESS} WJ (1-kpc bins), DR4 CJ, and field samples, with vertical dashed lines marking their medians (4.6, 5.9, 3.4, and 6.2\,kpc, respectively). (b) Mean host-minus-field migration distance $\Delta(R_{\rm g}-R_{\rm b})$ before matching and after reweighting field stars in $[\mathrm{Fe/H}]$, in $[\mathrm{Fe/H}]$ and $T_{\rm eff}$, and in $[\mathrm{Fe/H}]$ and FLAME age $\tau$, with $1\sigma$ bootstrap errors. At the final step, the pure guiding radius offsets are $\Delta R_{\rm g}=-0.013\pm0.031$ (HJs), $-0.001\pm0.060$ (WJs), and $-0.003\pm0.033$\,kpc (CJs), while the plotted points include small within-bin $\Delta R_{\rm b}$ residuals.}
\label{fig:rb}
\end{figure*}

\section{Results}\label{sec:results}

\subsection{Matched birth and guiding radii}\label{sec:offsets}
The birth radius distributions of our three host samples and the combined field are shown in Fig.~\ref{fig:rb}a. Without matching, \textit{Gaia} DR4 reproduces the reported inward offsets relative to field stars, with mean inward shifts of $1.5$\,kpc for HJs and $2.8$\,kpc for CJs and lower median birth radii across all three host populations (Table~\ref{tab:samples} and Fig.~\ref{fig:rb}a). Our HJ hosts have a mean birth radius of 5.2\,kpc, broadly similar to the 4.6\,kpc mean reported by \citet{chen_hostnon-host_2026}, although the underlying samples and birth radius prescriptions differ.

Figure~\ref{fig:rb}b shows how the host-minus-field migration distance changes as the field is matched in progressively more properties. Matching the field in $[\mathrm{Fe/H}]$ alone removes most of the unmatched offset for HJs and CJs. However, modest residuals persist in opposite directions, with CJ hosts still biased slightly inwards in birth radius while HJ and \textit{TESS} WJ hosts overshoot outwards. These opposing residuals likely reflect stellar mass selection rather than birthplace. In particular, astrometry favours nearby K dwarfs, whose FLAME ages are dominated by the prior and tend to be older than those of the hotter field. Transit surveys, on the other hand, favour hotter, younger F and G stars, an effect possibly compounded by tidal inspiral for HJs. After also matching in $T_{\rm eff}$, which requires no stellar ages, both the HJ and \textit{TESS} WJ offsets are consistent with zero, and matching in $[\mathrm{Fe/H}]$ and $M_*$ gives equivalent results. For CJs, matching in $[\mathrm{Fe/H}]$ and $T_{\rm eff}$ leaves a slight residual of $-0.14\pm0.05$\,kpc in $\Delta(R_{\rm g}-R_{\rm b})$. This residual becomes consistent with zero ($-0.05\pm0.06$\,kpc) once we apply the dwarf ($\log g_{\rm est}>4.25$) and main-sequence ridge ($\Delta M_G\ge-0.20$\,mag) cuts to the field controls.

\begin{figure}
\centering
\includegraphics[width=\columnwidth]{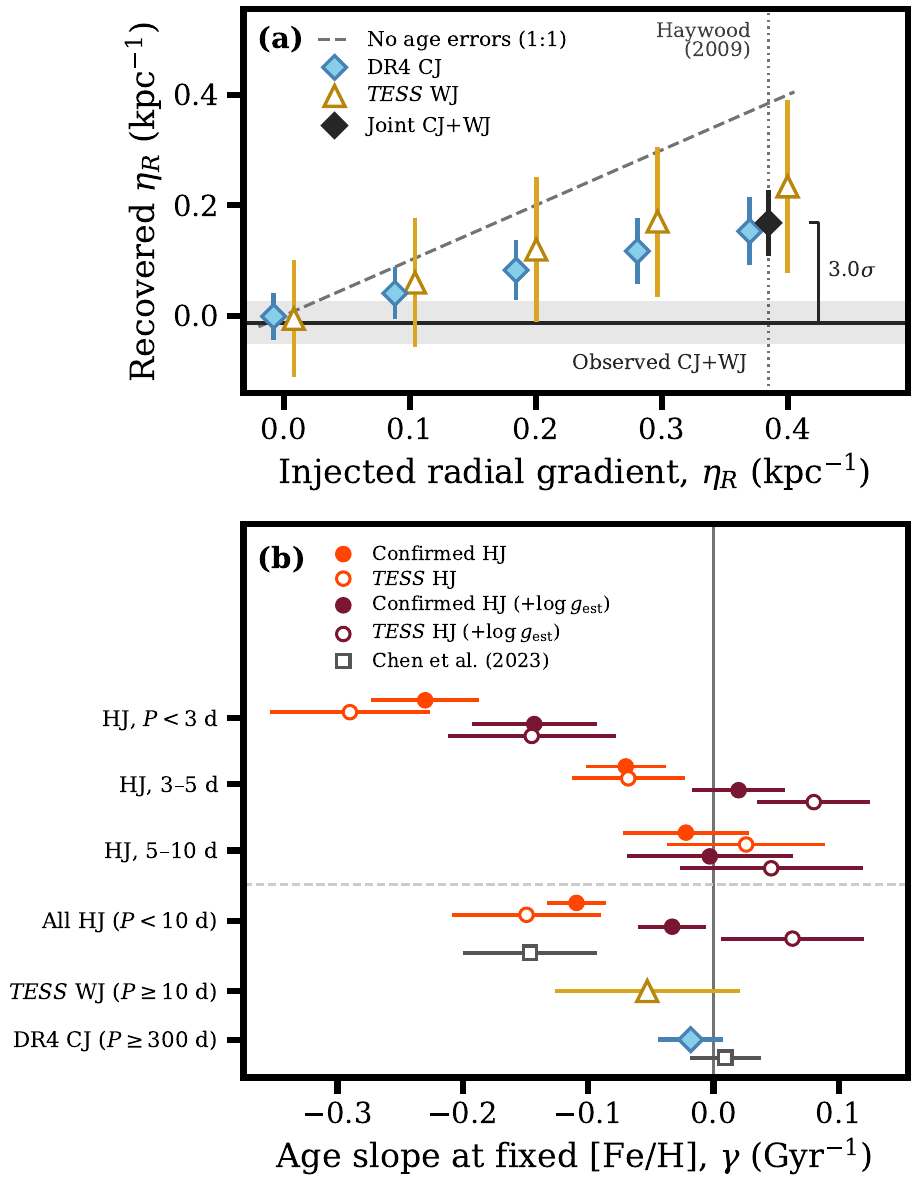}
\caption{(a) Injection--recovery test for the radial occurrence gradient $\eta_R$ using 500 synthetic realizations per point for our selection-corrected DR4 CJ and \textit{TESS} WJ models (mean and $1\sigma$ scatter). At the $\eta_R=0.38\,\mathrm{kpc}^{-1}$ gradient of \citet{haywood_correlation_2009}, the joint CJ+WJ expectation lies $3.0\sigma$ above our observed joint measurement (horizontal line and $1\sigma$ grey band). (b) Fitted age slope $\gamma$ at fixed $[\mathrm{Fe/H}]$ across period regimes, with $1\sigma$ errors. \textit{TESS} HJs use $T<11.5$ in the period bins and $T<10.5$ in the full $P<10$\,d sample. The selection-corrected \textit{TESS} WJ ($T<11.5$) and DR4 CJ slopes use the same symbols as in panel (a), and open grey squares show the \citet{chen_evolution_2023} rates propagated through FLAME age errors.}
\label{fig:inject}
\end{figure}

As explained in Section~\ref{sec:logic}, matching jointly in $[\mathrm{Fe/H}]$ and FLAME age tests only whether hosts now orbit at different Galactocentric radii. For all three populations, host guiding radii agree with the field within their $1\sigma$ uncertainties of $0.03$--$0.06$\,kpc (offsets $|\Delta R_{\rm g}|\le0.013$\,kpc, Fig.~\ref{fig:rb}b). We confirm this by fitting the migration parameter $\kappa$ directly in equation~(\ref{eq:loglaw}), finding it to be consistent with zero in all samples (Table~\ref{tab:channels}). As $\kappa$ is constrained by $R_{\rm g}$ at fixed $([\mathrm{Fe/H}],\tau)$, it does not suffer from age-error attenuation.

\subsection{Birthplace dependence of long-period giants}\label{sec:birthplace}
We first test how occurrence varies with true age at fixed metallicity. After correcting for FLAME age uncertainties (Section~\ref{sec:ageerr}), we find a slope of $\mathrm{d}\ln f/\mathrm{d}\tau_{\rm true}=-0.044\pm0.051$\,Gyr$^{-1}$, consistent with no underlying age trend. At 95 per cent confidence, occurrence can therefore rise by at most 4 per cent per Gyr ($+0.040$\,Gyr$^{-1}$), well below the $+0.11$ to $+0.21$\,Gyr$^{-1}$ implied by the scenario of \citet{haywood_correlation_2009} under published metallicity gradient histories (Table~\ref{tab:channels}).

Since older stars of a given metallicity formed further inwards, we fit the radial occurrence gradient $\eta_R$ directly against $R_{\rm b}([\mathrm{Fe/H}],\tau)$ from Table~\ref{tab:lu24}. After correcting for age-error attenuation via synthetic injections with $\kappa=0$ (Appendix~\ref{app:robust}), we obtain $\hat{\eta}_R=-0.023\pm0.086\,\mathrm{kpc}^{-1}$, placing a 95 per cent upper limit of $\eta_R<0.12\,\mathrm{kpc}^{-1}$ (at most 13 per cent per kpc, or $\lambda=\eta_R R_{\rm d}<0.31$ for $R_{\rm d}=2.6\pm0.5$\,kpc). Leaving $\kappa$ free alongside $\eta_R$ yields $\hat{\kappa}=-0.077\pm0.051\,\mathrm{kpc}^{-1}$ and $\hat{\eta}_R=+0.031\pm0.097\,\mathrm{kpc}^{-1}$, modestly relaxing the upper limit to $\eta_R<0.19\,\mathrm{kpc}^{-1}$. Comparing our baseline measurement against 500 synthetic realizations of the fivefold inner disc increase proposed by \citet{haywood_correlation_2009} ($\eta_R=0.38\,\mathrm{kpc}^{-1}$; Fig.~\ref{fig:inject}a), we find that while FLAME age errors attenuate the injected signal by more than half, only a single realization is at or below our observed value. Hence, we exclude this gradient at the $3.0\sigma$ level ($2.6\sigma$ when $\kappa$ is left free).

Examining the two populations individually yields consistent constraints, with DR4 CJs alone giving $\eta_R<0.14\,\mathrm{kpc}^{-1}$ ($2.7\sigma$) and \textit{TESS} WJs alone giving $\eta_R<0.24\,\mathrm{kpc}^{-1}$ ($1.7\sigma$; Fig.~\ref{fig:rob}). Restricting the CJ sample to companions below $5\,\mathrm{M_J}$ alongside \textit{TESS} WJs weakens the joint limit to $\eta_R<0.20\,\mathrm{kpc}^{-1}$ ($2.1\sigma$). Given that massive $5$--$13\,\mathrm{M_J}$ planets dominate the astrometric sample, our $3.0\sigma$ exclusion thus pertains primarily to super-Jupiters (Section~\ref{sec:limitations}).

A key systematic uncertainty in our joint fit arises from photometric vetting near the main-sequence turn-off, which preferentially removes older, brighter hosts above $5700$\,K and thereby mimics a deficit of planets around older stars. Without any evolutionary-state control ($\Delta M_G$ and $\log g_{\rm est}$), this selection bias artificially tightens our bound to $\eta_R<0.03\,\mathrm{kpc}^{-1}$ ($4.0\sigma$). Including the linear $\Delta M_G$ term across all temperatures yields our fiducial $3.0\sigma$ exclusion, whereas excluding the 76 CJ hosts above $5700$\,K altogether weakens the joint exclusion with \textit{TESS} WJs to $2.2\sigma$ ($\eta_R<0.23\,\mathrm{kpc}^{-1}$; Fig.~\ref{fig:rob}). This reduction is to be expected, as FLAME ages carry limited leverage for cooler K dwarfs, leaving these 76 hosts and \textit{TESS} WJ hosts to contribute far more to the age sensitivity per star. We therefore caution that the exact $3.0\sigma$ significance depends on our treatment of the turn-off. Additional full-sample systematic tests are summarized in Fig.~\ref{fig:rob} and Appendix~\ref{app:robust}.

As a check on the cool K-dwarf regime that does not rely on FLAME ages, we compare the vertical actions $J_z$ of CJ hosts to field controls matched in $[\mathrm{Fe/H}]$, $T_{\rm eff}$, and distance, since older disc stars are dynamically heated to larger $J_z$. We find no significant excess in vertical heating ($\Delta\ln J_z=+0.045\pm0.070$), which places CJ hosts ${\approx}1.4\sigma$ below the $+0.14$ excess predicted for $\eta_R=0.38\,\mathrm{kpc}^{-1}$ from reweighted GALAH DR4 stars. Since this test uses the same CJ sample, it is not statistically independent of our FLAME-age bound.

To quantify how much of the planet--metallicity correlation an allowed inner disc gradient could mimic, we draw mock hosts from the CJ and WJ field controls with no intrinsic metallicity dependence ($\beta_{\rm true}=0$), weighted by $\mathrm{e}^{-\eta_RR_{\rm b}}$ and propagated through GSP-Spec $[\mathrm{M/H}]$ scatter ($0.135$\,dex) and FLAME age errors. For $\eta_R=0.38\,\mathrm{kpc}^{-1}$, this generates apparent metallicity slopes of $\beta=1.00\pm0.12\,\mathrm{dex}^{-1}$ for CJs and $1.23\pm0.22\,\mathrm{dex}^{-1}$ for WJs. While comparable to the observed WJ and RV slopes ($1.16$--$1.2\,\mathrm{dex}^{-1}$, Table~\ref{tab:channels}), this falls ${\sim}3\sigma$ short of our DR4 CJ slope ($1.73\pm0.20\,\mathrm{dex}^{-1}$), even though astrometric selection may partly steepen the latter (Section~\ref{sec:tides}). Under our baseline bound ($\eta_R<0.12\,\mathrm{kpc}^{-1}$), an inner disc gradient can therefore account for at most a fifth of the CJ metallicity slope and a third of the WJ and RV slopes (Table~\ref{tab:channels}).

\begin{table}
\centering
\caption{Literature predictions and \textit{Gaia} DR4 constraints for each channel in equation~(\ref{eq:law}). Errors are $1\sigma$ and limits are 95 per cent.}
\label{tab:channels}
\footnotesize
\setlength\tabcolsep{3.5pt}
\begin{tabular}{@{}lcc@{}}
\toprule
Observable & Prediction & DR4 result \\
\midrule
\multicolumn{3}{@{}l}{\textit{Composition}} \\
CJ ($\alpha$, $\beta$)$^{\rm a}$ & $+1.0$, $1.2$ & $+0.50\pm0.46$, $1.73\pm0.20$ \\
WJ ($\alpha$, $\beta$)$^{\rm a}$ & $+1.0$, $1.2$ & $+1.27\pm1.56$, $1.16\pm0.70$ \\
HJ ($\alpha$, $\beta$)$^{\rm a,b}$ & $-0.9$ to $-2.0$, $1.6$ & $-1.2$ to $-1.5$, $1.1$--$1.7$ \\
$b_\alpha/b_{\rm Fe}$ for HJs$^{\rm a}$ & $0.51$--$0.66$ & $0.50\pm0.18$ \\
\addlinespace
\multicolumn{3}{@{}l}{\textit{Migration}} \\
$\Delta R_{\rm g}$ (kpc) & $0$ & $|\Delta R_{\rm g}|\le0.013$ ($\sigma\le0.06$) \\
$\kappa$ (kpc$^{-1}$)$^{\rm c}$ & $0$ & $|\kappa|<0.17$--$0.21$ \\
\addlinespace
\multicolumn{3}{@{}l}{\textit{Birthplace (long-period giants)}} \\
$\mathrm{d}\ln f/\mathrm{d}\tau_{\rm true}$ (Gyr$^{-1}$)$^{\rm d}$ & $+0.11$ to $+0.21$ & $-0.044\pm0.051$ (${<}{+}0.040$) \\
$\eta_R$ (kpc$^{-1}$)$^{\rm d}$ & $0.38$ & $-0.023\pm0.086$ (${<}0.12$) \\
\addlinespace
\multicolumn{3}{@{}l}{\textit{Tides}} \\
HJ $\gamma$, raw (Gyr$^{-1}$)$^{\rm b,e}$ & $-0.15$ & $-0.10$ to $-0.15$ \\
HJ $\gamma$, $+\log g_{\rm est}$ (Gyr$^{-1}$)$^{\rm b,e}$ & $-0.14$ & $-0.03$ to $+0.06$ \\
\bottomrule
\end{tabular}
\par\smallskip
\raggedright\footnotesize
$^{\rm a}$ Predictions: \citet{johnson_giant_2010} for CJs and WJs, \citet{beleznay_exploring_2022}, \citet{cui_demographics_2026-1}, and \citet{chen_evolution_2023} for HJs, and refractory solids \citep{asplund_chemical_2009} for $b_\alpha/b_{\rm Fe}$ ($0.57$ when matched in apparent $G$ magnitude, Appendix~\ref{app:alpha_details}). $^{\rm b}$ Result ranges span the confirmed, \textit{TESS} $T<11.5$, and \textit{TESS} $T<10.5$ HJ samples. $^{\rm c}$ Two-sided 95 per cent bounds: $<0.17$ for confirmed HJs and $<0.21$ for CJs and \textit{TESS} HJs. For \textit{TESS} WJs, $\kappa=+0.06\pm0.12$\,kpc$^{-1}$. $^{\rm d}$ Benchmark: \citet{haywood_correlation_2009}. Joint CJ+WJ results with $\kappa=0$ corrected for age-error attenuation, with one-sided 95 per cent upper limits in parentheses. This gradient is excluded at $3.0\sigma$ (or $2.6\sigma$ with $\kappa$ free, Section~\ref{sec:birthplace}). At the $\kappa=0$ ($\kappa$-free) upper limit, an inner disc gradient mimics at most $\beta=0.34\pm0.11$ ($0.52\pm0.11$)\,dex$^{-1}$ for CJs and $0.43\pm0.19$ ($0.65\pm0.20$)\,dex$^{-1}$ for WJs. $^{\rm e}$ Predictions: \citet{chen_evolution_2023} rate ($-0.20$\,Gyr$^{-1}$) propagated through FLAME age errors without ($-0.15$) and with ($-0.14$) $\log g_{\rm est}$. At $P<3$\,d, the $\log g_{\rm est}$-corrected slopes remain $-0.14\pm0.05$ (confirmed) and $-0.15\pm0.07$\,Gyr$^{-1}$ (\textit{TESS}, Section~\ref{sec:tides}).
\end{table}

\subsection{Hot Jupiter ages and tidal inspiral}\label{sec:tides}
The age slope $\gamma$ at fixed $[\mathrm{Fe/H}]$ is shown for each population in Fig.~\ref{fig:inject}b, with HJs further split by orbital period. In the uncorrected FLAME age fits, HJ hosts are younger than field stars in both the confirmed and \textit{TESS} samples ($\gamma=-0.10$ to $-0.15$\,Gyr$^{-1}$ for $P<10$\,d). The trend is steepest at $P<3$\,d ($\gamma\approx-0.25$\,Gyr$^{-1}$), weakens at $3$--5\,d, and disappears beyond 5\,d. This period dependence is also present in the transit-only \textit{TESS} sample, and remains unchanged after controlling for \textit{Gaia} RVS rotational broadening $\ln v_{\rm broad}$ or restricting to slow rotators with $v_{\rm broad}<15$\,km\,s$^{-1}$ (Appendix~\ref{app:robust}). Propagating the HJ decay rate of \citet{chen_evolution_2023} ($-0.20\pm0.06$\,Gyr$^{-1}$) through FLAME age errors gives $-0.15$\,Gyr$^{-1}$ (open grey square in Fig.~\ref{fig:inject}b), though we note that our single-exponential $\gamma$ averages over the broken age--frequency relation near $2$\,Gyr found by \citet{chen_origin_2026}.

Using GALAH DR4 $[\mathrm{Y/Mg}]$ chemical-clock ages \citep{nissen_high-precision_2015, casali_tracing_2025}, we find that the 24 HJ hosts with clean GALAH spectra are $1.7\pm0.8$\,Gyr younger than field stars matched in $[\mathrm{Fe/H}]$, $T_{\rm eff}$, and $\log g$, consistent with tidal destruction \citep{hamer_hot_2019}, whereas the 14 CJ hosts show no significant offset ($-0.2\pm0.8$\,Gyr). In contrast to short-period HJs, our selection-corrected FLAME fits for DR4 CJs and \textit{TESS} WJs show no significant age trend (Fig.~\ref{fig:inject}b), matching the CJ rate of \citet{chen_evolution_2023} ($+0.02\pm0.03$\,Gyr$^{-1}$), and the flat $5$--10\,d HJ slope similarly shows no inner disc excess (Appendix~\ref{app:robust}).

However, interpreting the FLAME age trend for HJs is complicated by the degeneracy between stellar age and radius, both of which increase along the main sequence. To test whether the observed trend reflects stellar age or size, we include $\log g_{\rm est}$ in the HJ fits. Doing so halves the $P<3$\,d slope to $-0.14\pm0.05$\,Gyr$^{-1}$ (confirmed) and $-0.15\pm0.07$\,Gyr$^{-1}$ (\textit{TESS}), while leaving no significant trend at $3$--$5$\,d or across the full $P<10$\,d samples (Fig.~\ref{fig:inject}b and Table~\ref{tab:channels}). The resulting integrated slopes ($-0.03$ to $+0.06$\,Gyr$^{-1}$) are significantly shallower than the \citet{chen_evolution_2023} rate, even though our injection tests show that roughly two thirds of a true $-0.20$\,Gyr$^{-1}$ decay signal survives both FLAME age uncertainties and the inclusion of $\log g_{\rm est}$ (recovering $-0.14$\,Gyr$^{-1}$). Conversely, a preference for smaller host stars with no additional age dependence is sufficient to reproduce the uncorrected integrated slopes, so their agreement with the propagated \citet{chen_evolution_2023} rate cannot be taken as independent confirmation of age-driven decay. Even after restricting both hosts and controls to $R_*<1.8\,\mathrm{R}_\odot$, we find this trend towards smaller hosts to be strong at $P<5$\,d but absent at $5$--$10$\,d and among \textit{TESS} WJs. Since transit-depth selection is not expected to weaken at longer orbital periods, where fewer transits are observed, and bright \textit{TESS} HJ detection is nearly complete (Section~\ref{sec:selection}), this period dependence is unlikely to be purely observational. Instead, it suggests that short-period HJs are preferentially lost around more evolved stars, consistent with the strong dependence of tidal inspiral on stellar radius \citep{barker_tidal_2009, jackson_observational_2009, penev_empirical_2018, barker_tidal_2020}.

On the other hand, we find no corresponding signature of host youth among short-period systems in their vertical kinematics. Matching HJ hosts to field controls in $[\mathrm{Fe/H}]$, $T_{\rm eff}$, distance, and $|\sin b|$, we see only a marginal tendency for bright \textit{TESS} HJs ($T<10.5$) to be kinematically colder than the field ($\Delta\ln J_z=-0.27\pm0.13$), with no significant offset in either the wider $T<11.5$ or confirmed samples. Furthermore, vertical actions exhibit no significant dependence on orbital period in either sample, with $\Delta\ln J_z=+0.04\pm0.09$ at $P<3$\,d compared to $-0.11\pm0.12$ at $5$--$10$\,d for confirmed HJs. Notably, \citet{schmidt_most_2026} reported the opposite ordering in velocity dispersions, with hosts of $P<4.55$\,d HJs appearing kinematically older than those of $4.55$--$10$\,d HJs, which they interpreted as reflecting late arrival via high-eccentricity migration followed by tidal inspiral. Overall, the FLAME-age trend at short periods is broadly compatible with tidal inspiral, although we cannot fully disentangle the effects of stellar age and radius.

Finally, the fitted mass and metallicity slopes are in good agreement with published occurrence scalings (Table~\ref{tab:channels}), suggesting that our completeness models are reasonable. HJs reproduce the negative stellar mass scaling seen in \textit{TESS} occurrence studies \citep{beleznay_exploring_2022, cui_demographics_2026-1}, while CJs and \textit{TESS} WJs recover the positive RV mass and metallicity scalings of \citet{johnson_giant_2010}. The steep CJ metallicity slope for a sample dominated by $5$--$13\,\mathrm{M_J}$ companions is consistent with \citet{gaia_collaboration_gaia_2026-2}, who analyse the same DR4 companion and GSP-Spec metallicity data and find no decline in host metallicity above $4$--$10\,\mathrm{M_J}$, instead placing the transition to lower host metallicities at $23.1\pm1.2\,\mathrm{M_J}$. This contrasts with earlier studies finding that the preference for metal-rich hosts weakens above ${\sim}4\,\mathrm{M_J}$ \citep{santos_observational_2017} or disappears above ${\sim}10\,\mathrm{M_J}$ \citep{schlaufman_evidence_2018}. While our steep metallicity scaling points towards a core-accretion population rather than brown-dwarf or binary contamination, a metallicity-dependent selection effect in the astrometric sample may also contribute.

\subsection{Anticorrelated GSP-Spec abundance errors}\label{sec:alpha}
In medium-resolution RVS spectra, GSP-Spec fits $[\mathrm{M/H}]$ and $[\alpha/\mathrm{Fe}]$ simultaneously, producing anticorrelated measurement errors, a known spectroscopic degeneracy of Ca\,{\sc ii} triplet fitting \citep{palicio_gaia_2026}. For the 9654 field controls overlapping GALAH DR4 or APOGEE DR17 \citep{buder_galah_2025, abdurrouf_seventeenth_2022}, we find GSP-Spec residual dispersions of ${\sim}0.14$\,dex in $[\mathrm{M/H}]$ and ${\sim}0.10$\,dex in $[\alpha/\mathrm{Fe}]$. Their anticorrelation strengthens from $r=-0.46$ for K stars ($4500$--$5700$\,K) to $r=-0.73$ for F stars ($6100$--$7000$\,K).

In demographic studies, this error covariance interacts with metallicity selection through a differential Eddington bias, whereby measurement uncertainties preferentially scatter stars from more populated to less populated parts of a distribution. Since giant planet hosts are drawn from a more metal-rich parent population than field stars, controls at a given measured $[\mathrm{M/H}]$ are more likely to have scattered upwards from the lower-metallicity field peak, leaving matched hosts intrinsically more metal-rich. Their $[\mathrm{M/H}]$ measurement errors are therefore systematically more negative than those of the controls, pushing their measured $[\alpha/\mathrm{Fe}]$ upwards relative to the field through the error anticorrelation and creating an apparent $\alpha$-enhancement even in the absence of any true excess. We refer to this effect as error leakage, which can mimic an $[\alpha/\mathrm{Fe}]$ signal and may also inflate genuine $[\alpha/\mathrm{Fe}]$ trends in planet hosts \citep{adibekyan_overabundance_2012, bashi_small_2019, sussholz_stellar_2026}.

\begin{figure}
\centering
\includegraphics[width=\columnwidth]{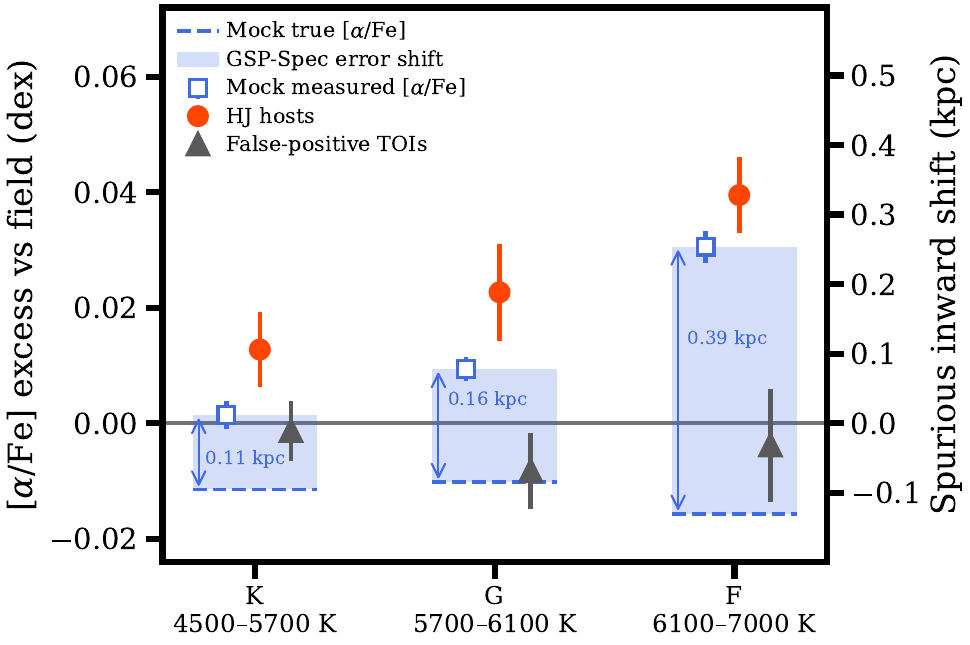}
\caption{Apparent GSP-Spec $[\alpha/\mathrm{Fe}]$ excess at fixed measured $[\mathrm{M/H}]$ in the K-, G-, and F-star bins for \textit{TESS} HJ hosts and false-positive TOIs relative to matched field stars, with $1\sigma$ errors. For mock hosts selected purely on true $[\mathrm{Fe/H}]$, differential Eddington bias leaves them slightly $\alpha$-poor intrinsically (dashed lines), while GSP-Spec error covariance adds the shaded upward shift to give the mock measured excess (open blue squares). The right-hand axis converts $[\alpha/\mathrm{Fe}]$ offsets into spurious inward birth radius shifts at $8.3$\,kpc\,dex$^{-1}$, with each shaded bar labelled by its total shift.}
\label{fig:alpha}
\end{figure}

Figure~\ref{fig:alpha} compares the observed $[\alpha/\mathrm{Fe}]$ excess of \textit{TESS} HJ hosts with that of mock hosts selected purely on external $[\mathrm{Fe/H}]$ (Appendix~\ref{app:alpha_details}). Because \textit{TESS} HJ hosts extend to hotter stars where the error anticorrelation is strongest, error leakage reproduces nearly 80 per cent of the observed excess in F stars and roughly 40 per cent in G stars, falling to around 10 per cent in K stars. By contrast, the 209 false-positive TOIs show no significant excess across any temperature bin. Similarly, DR4 CJ hosts, 84 per cent of which fall in the K-star bin where the anticorrelation is weakest, show a negligible excess ($+0.001\pm0.002$\,dex), matching our mock prediction.

To test this mechanism independently, we cross-match HJ hosts with external high-resolution surveys. Among the 38 HJ hosts overlapping GALAH DR4 or APOGEE DR17, matching in external $[\mathrm{Fe/H}]$ rather than GSP-Spec $[\mathrm{M/H}]$ halves the apparent GSP-Spec $[\alpha/\mathrm{Fe}]$ excess from $+0.030\pm0.014$ to $+0.014\pm0.017$\,dex, while external $[\mathrm{Mg/Fe}]$ shows no significant excess ($+0.006\pm0.007$\,dex). Likewise, for 91 HJ hosts in the TRES catalogue \citep{ditomasso_sample_2026}, the GSP-Spec $[\alpha/\mathrm{Fe}]$ excess falls from $+0.038\pm0.011$ to $+0.011\pm0.012$\,dex when matched in TRES $[\mathrm{Fe/H}]$.

We also quantify how steeply the odds of hosting an HJ rise with $[\alpha/\mathrm{Fe}]$ at fixed $[\mathrm{M/H}]$, finding that error leakage accounts for nearly half of the observed slope. The remaining $2.7\sigma$ excess corresponds to $0.50\pm0.18$ times the true metallicity slope ($b_\alpha/b_{\rm Fe}$, Table~\ref{tab:channels}), broadly consistent with the $0.51$--$0.66$ expected if $\alpha$-elements act purely through refractory protoplanetary disc solids (\citealt{asplund_chemical_2009, bitsch_influence_2020}; Appendix~\ref{app:alpha_details}). For $[\alpha/\mathrm{Fe}]$-dependent birth radius prescriptions, however, a GALAH-calibrated relation \citep{rampalli_disentangling_2025} has a slope of $-8.3$\,kpc\,dex$^{-1}$ at $[\mathrm{Fe/H}]=+0.15$, so error covariance alone shifts inferred birth radii of metal-rich hosts inwards by $0.1$--$0.4$\,kpc (Fig.~\ref{fig:alpha}), up to a quarter of the unmatched offset. Studies deriving $[\alpha/\mathrm{Fe}]$-dependent birth radii from GSP-Spec abundances should therefore account for this covariance.

\section{Discussion}\label{sec:discussion}

\subsection{Galactic context: the solar neighbourhood migrator sequence}\label{sec:migrator}
\begin{figure}
\centering
\includegraphics[width=\columnwidth]{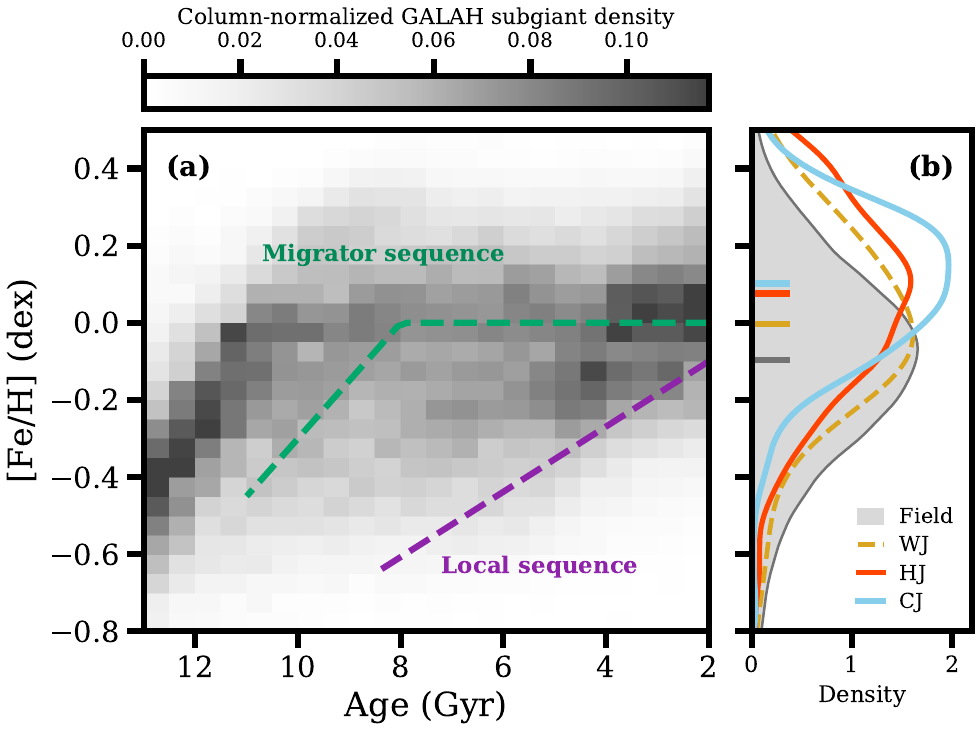}
\caption{(a) Column-normalized age--metallicity distribution of GALAH DR4 subgiants, overlaid with the migrator (green dashed) and local (purple dashed) sequences of \citet{zhang_observational_2025}. (b) Marginal $[\mathrm{Fe/H}]$ distributions of field stars (grey filled) and WJ (yellow dashed), HJ (red), and CJ (blue) hosts after shifting GSP-Spec $[\mathrm{M/H}]$ by $-0.059$\,dex on to the GALAH $[\mathrm{Fe/H}]$ scale, with short horizontal ticks marking each sample median.}
\label{fig:seq}
\end{figure}

The physical origin of the unmatched birth radius offset is illustrated by the Galactic age--metallicity distribution of the solar neighbourhood. In the slowing-bar model of \citet{zhang_observational_2025}, local disc stars older than ${\sim}2$\,Gyr separate into a flat migrator sequence of stars transported outwards by the bar's corotation resonance and a steeper sequence of locally formed stars. Both sequences are overlaid on the age--metallicity distribution of GALAH DR4 subgiants in Fig.~\ref{fig:seq}a. Among these subgiants, nearly all stars older than 2\,Gyr at $[\mathrm{Fe/H}]\ge0$ lie on the migrator sequence, falling to 52 per cent at $[\mathrm{Fe/H}]=-0.2$ and 27 per cent at $[\mathrm{Fe/H}]=-0.4$.

As shown in Fig.~\ref{fig:seq}b, all three host samples are more metal-rich than the field and overlap the metallicity range of the migrator sequence. After shifting our hosts' GSP-Spec $[\mathrm{M/H}]$ on to the GALAH scale, we count stars younger than $2$\,Gyr as outside the migrator region, since the two sequences are not defined at these ages (beyond the right edge of Fig.~\ref{fig:seq}a). We find that $68$--$90$ per cent of hosts in each sample fall in the migrator region of \citet{zhang_observational_2025}, compared to $59$ per cent of the combined field.

However, when controls are matched in $[\mathrm{M/H}]$ alone, small 2--3$\sigma$ residuals remain, as the younger, hotter HJ host sample includes more stars below 2\,Gyr, which are counted outside the migrator region. After matching controls in both $[\mathrm{M/H}]$ and $T_{\rm eff}$, we find every host population to agree with the predicted field fraction to within ${\sim}1\sigma$. Giant planet hosts therefore appear to populate the migrator sequence at a rate consistent with their metallicity and temperature distributions, with no additional preference for radial migration.

\subsection{Implications for planet formation and Galactic archaeology}\label{sec:implications}
Several recent studies have inferred inner disc birth radii and enhanced outward migration for giant planet hosts (\citealt{teixeira_where_2025, garcia-delgado_probing_2026, chen_hostnon-host_2026}; see also \citealt{dantas_galactic_2026}), relying either on unmatched comparisons or on controls not matched in $[\mathrm{Fe/H}]$. Our results address the degeneracy raised by \citet{rampalli_disentangling_2025} and suggest that these inferred trends are due to host demographics, as controlling for metallicity and temperature removes the offset even without age matching.

This may also explain the tentative finding of \citet{chen_hostnon-host_2026} that \textit{Kepler} HJ hosts formed inwards of the hosts of 15 longer-period transiting Jupiters (means of $4.6$ vs $5.7$\,kpc). Since their comparisons did not control for $[\mathrm{Fe/H}]$, the higher metallicity of HJ hosts naturally maps into a smaller inferred $R_{\rm b}$. We find the same ordering between our HJ and WJ medians ($4.6$ vs $5.9$\,kpc, or $5.4$\,kpc for \textit{TESS} HJs), whereas DR4 astrometric CJs lie even further inwards (median $3.4$\,kpc) because they predominantly orbit older, cooler, metal-rich K dwarfs (Table~\ref{tab:samples}). In all cases, these offsets largely disappear once controls are matched in $[\mathrm{Fe/H}]$ and $T_{\rm eff}$ (Fig.~\ref{fig:rb}b).

Our age-based constraints on long-period giants (Section~\ref{sec:birthplace}) also break the $[\mathrm{Fe/H}]$--$R_{\rm b}$ degeneracy at fixed metallicity, favouring host star composition over inner disc surface density as the primary driver of the planet--metallicity correlation. A modest secondary gradient of up to $\eta_R=0.12\,\mathrm{kpc}^{-1}$ (for $\kappa=0$) remains consistent with the data, while a fivefold inner disc increase ($\eta_R=0.38\,\mathrm{kpc}^{-1}$) is excluded. However, our mock host simulations show that even at this upper limit an inner disc gradient can account for at most a fifth of the CJ metallicity slope and a third of the WJ and RV slopes (Section~\ref{sec:birthplace}). The lack of a guiding radius offset across all three populations (Fig.~\ref{fig:rb}b) and the flat HJ age slope beyond $P=5$\,d (Fig.~\ref{fig:inject}b) further point to HJs and CJs forming in similar Galactic environments, without requiring an inner disc trigger for HJ formation or migration.

Most local giant planet hosts are still inferred to have formed inside the solar circle ($R_{\rm b}<8.2$\,kpc), representing $67$--$95$ per cent of our WJ, HJ, and CJ samples (medians $3.4$--$5.9$\,kpc). In the inner disc, ambient gas density \citep{winter_planet_2024}, stellar density, and external far-ultraviolet (FUV) irradiation \citep{winter_external_2019} are all higher than at $R_0=8.2$\,kpc, and Galactic tidal fields that perturb wide-orbit planets and wide binaries are also stronger \citep{veras_exoplanets_2013, kaib_planetary_2013, grishin_substantial_2026}. While close stellar flybys within 30\,au remain rare ($0.7$ per cent over 5\,Gyr at 4\,kpc, Section~\ref{sec:framework}), wider encounters that perturb outer companions and could trigger high-eccentricity migration are more frequent.

Many giant planet population synthesis models still adopt isolated solar neighbourhood boundary conditions, with a $[\mathrm{Fe/H}]=0$ baseline, minimal FUV fields, and a local stellar density of ${\sim}0.1$\,pc$^{-3}$ \citep[e.g.][]{ida_toward_2004, emsenhuber_new_2021}. Although we benchmark our results against the surface-density scaling of \citet{haywood_correlation_2009}, our occurrence model constrains the radial gradient $\eta_R\equiv-\mathrm{d}\ln f/\mathrm{d}R_{\rm b}$ directly. After accounting for the elevated solid budget of metal-rich stars, we obtain $\eta_R=-0.023\pm0.086\,\mathrm{kpc}^{-1}$, corresponding to a two-sided 95 per cent interval of $-0.19<\eta_R<0.15\,\mathrm{kpc}^{-1}$ with $\kappa=0$. This rules out both a strong inner disc enhancement from higher gas densities and a strong suppression by external photoevaporation or stellar flybys. A flat net gradient ($\eta_R\approx0$) is consistent with giant planet occurrence at fixed metallicity being largely insensitive to the Galactic birth environment, though opposing inner disc effects could also roughly cancel in bulk occurrence.

For the massive $1$--$4$\,au companions that dominate our DR4 CJ sample, the absence of strong inner disc suppression ($\eta_R>-0.19\,\mathrm{kpc}^{-1}$) indicates that, if they form primarily by core accretion, inner disc conditions do not severely impede gas giant assembly within a few au. Giant planet cores at these radii may accrete gas rapidly enough to withstand external FUV photoevaporation of the outer disc \citep{winter_external_2019}, while higher inner disc gas surface densities and ambient infall \citep{winter_planet_2024} may further offset FUV stripping in the $1$--$4$\,au region. Because external photoevaporation erodes the disc from the outside in, however, it could still truncate wider-orbit populations beyond ${\sim}10$\,au that our sample does not probe. Alongside the lack of a demographic excess in local phase space overdensities (\citealt{kontiainen_hot_2025}; see also \citealt{royle_little_2026}), our findings indicate that bulk giant planet occurrence across the Galactic thin disc is governed primarily by local protoplanetary solid budgets. Any environmental imprint of the birth location may therefore be more discernible in orbital architectures or wider orbits at fixed $[\mathrm{Fe/H}]$ than in overall occurrence rates.

Our results are in line with Galactic planet population synthesis models tying giant planet occurrence in the Milky Way primarily to local chemical enrichment \citep{nielsen_planet_2023, baba_exploring_2023, boettner_populating_2024}, as well as with the reduced planet incidence in older, metal-poor populations \citep{bashi_exoplanets_2022, zink_scaling_2023} and the low hot Jupiter rate in the Galactic halo \citep{bashi_exoplanets_2026}. The absence of any guiding radius offset at fixed metallicity and age, together with our bound on $\eta_R$, suggests that corotation churning \citep{sellwood_radial_2002, frankel_keeping_2020} does not strongly disrupt giant planet systems.

Finally, while hosts of HJs with $P<5$\,d appear systematically younger and less evolved than field stars, including $\log g_{\rm est}$ removes the age trend at 3--5\,d and halves it at $P<3$\,d, with no corresponding trend in vertical kinematics (Section~\ref{sec:tides}). This suggests that much of the tidal loss is driven by stellar expansion rather than rapid main-sequence decay. On the main sequence, more gradual decay, potentially offset in part by late arrivals via high-eccentricity migration \citep{chen_origin_2026, schmidt_most_2026}, would yield only a weak kinematic period gradient. As hosts expand towards the main-sequence turn-off, however, engulfment accelerates rapidly with radius, leaving a pronounced deficit of close-in giants around evolved stars.

\subsection{Limitations}\label{sec:limitations}
Several methodological caveats should be kept in mind when interpreting our results. As noted in Section~\ref{sec:selection}, \textit{Gaia} DR4 provides no official astrometric selection function \citep{sahlmann_gaia_2026, gaia_collaboration_gaia_2026}. Although our approximate completeness model recovers the positive RV stellar mass scaling and our bound on $\eta_R$ remains insensitive to scaling the detection threshold by up to a factor of two, deriving absolute CJ occurrence rates will ultimately require end-to-end injection--recovery simulations of \textit{Gaia} epoch astrometry \citep{gaia_collaboration_gaia_2026}. In our long-period fits, we have also set $\gamma=0$, implicitly assuming that wide giants do not experience significant dynamical loss over Gyr time-scales and that their formation efficiency at fixed $[\mathrm{Fe/H}]$ has remained constant over cosmic time, whereas a genuine decline with age could partially offset a positive $\eta_R$.

Furthermore, due to their larger sample size, \textit{Gaia} DR4 CJs carry ${\approx}87$ per cent of the inverse-variance weight in our joint fit, while the 76 CJ hosts above $5700$\,K and the \textit{TESS} WJ hosts provide most of the per-star age leverage (Section~\ref{sec:birthplace}). Our $3.0\sigma$ exclusion therefore constrains massive $5$--$13\,\mathrm{M_J}$ companions most tightly, whereas the sub-$5\,\mathrm{M_J}$ regime remains less well constrained. Existing blind RV surveys such as the California Legacy Survey \citep{fulton_california_2021} target smaller samples of older, chromospherically quiet stars and currently lack the sample size and age baseline required to tighten these bounds. We also note that even if 10 per cent of the CJ sample consisted of unrecognized binaries or spurious orbital solutions with no birth radius dependence, more than six times the expected luminous-companion contamination (Section~\ref{sec:samples}), the joint exclusion would weaken only modestly, to $2.7\sigma$ (Fig.~\ref{fig:rob}).

Our birth radius mapping in equation~(\ref{eq:rb}) relies on an empirical calibration of GALAH DR4 subgiants following \citet{lu_there_2024}, together with simulation-validated assumptions linking mono-age metallicity dispersion to the radial metallicity gradient. Nevertheless, our main conclusions are insensitive to the exact functional form of $R_{\rm b}([\mathrm{Fe/H}],\tau)$. Both the null guiding radius offset and the flat true-age slope (Section~\ref{sec:birthplace}) require no birth radius prescription. In our main fits, $\eta_R$ is fitted directly against $R_{\rm b}([\mathrm{Fe/H}],\tau)$, which is non-linear in age and metallicity, giving a more conservative bound than scaling the age slope by the mean derivative $\mathrm{d}R_{\rm b}/\mathrm{d}\tau$ (Section~\ref{sec:framework}).

Since our radial bound relies primarily on the age sensitivity $\partial R_{\rm b}/\partial\tau$ at fixed $[\mathrm{Fe/H}]$, we have verified its robustness across alternative chemical evolution reconstructions \citep{minchev_estimating_2018, ratcliffe_unveiling_2023, lu_there_2024}, a flatter gradient history, an inner bar floor ($R_{\rm b}\ge3$\,kpc), and intrinsic ISM scatter ($0.06$\,dex). In all cases, the additional systematic uncertainty is modest, leaving our exclusion at a comparable or stronger level (Appendix~\ref{app:robust}), and reconciling a fivefold inner disc enhancement with our data would require $|\partial R_{\rm b}/\partial\tau|_{[\mathrm{Fe/H}]}$ to be two to three times smaller than in published Milky Way models. Similarly, while GSP-Spec $[\mathrm{M/H}]$ uncertainties of 0.12--0.15\,dex introduce a differential Eddington bias, leaving hosts intrinsically 0.05--0.08\,dex more metal-rich than matched controls and biasing $\Delta R_{\rm g}$ by at most 0.02--0.03\,kpc, propagating both noisy $[\mathrm{M/H}]$ and FLAME ages keeps the joint exclusion at $2.8$--$3.1\sigma$ (Appendix~\ref{app:robust}). Finally, although TRES spectroscopy \citep{ditomasso_sample_2026} confirms GSP-Spec error leakage across 91 HJ hosts, within-survey comparisons of $[\alpha/\mathrm{Fe}]$ between hosts and controls remain limited to the 38 HJ hosts overlapping GALAH DR4 or APOGEE DR17. Larger spectroscopic overlaps and asteroseismic ages from missions such as \textit{PLATO} will help tighten both the sub-$5\,\mathrm{M_J}$ birthplace constraints and the intrinsic $\alpha$-element trend.

\section{Conclusions}\label{sec:conclusions}
In this work, we have used homogeneous \textit{Gaia} DR4 data for hot, warm, and cold Jupiter hosts alongside matched field controls to test whether the inferred inner disc birth radii of giant planet hosts reflect an intrinsic dependence on birth environment or underlying host star demographics. Our main conclusions are as follows:
\begin{enumerate}
\item Matching field controls in $[\mathrm{Fe/H}]$ and $T_{\rm eff}$, without invoking stellar ages, eliminates the unmatched inner disc birth radius offset for HJs and nearly all of the offset for CJs, indicating that these apparent shifts are driven by host demographics. At fixed metallicity and age, the guiding radii of all three giant planet populations are statistically indistinguishable from the field within $0.03$--$0.06$\,kpc uncertainties.
\item Beyond metallicity, the occurrence of long-period giant planets exhibits no strong dependence on Galactic birth radius. After correcting for FLAME age uncertainties and survey selection with $\kappa=0$, we measure a flat radial gradient of $\eta_R=-0.023\pm0.086\,\mathrm{kpc}^{-1}$, limiting any inward enhancement to at most 13 per cent per kpc at 95 per cent confidence. This excludes the fivefold inner disc increase proposed by \citet{haywood_correlation_2009} at the $3.0\sigma$ level, although this bound applies primarily to massive $5$--$13\,\mathrm{M_J}$ companions and depends on our treatment of main-sequence turn-off selection.
\item Hosts of HJs with $P<5$\,d appear systematically younger and less evolved than field stars in FLAME, a pattern that persists after controlling for rotational broadening, whereas no significant trend is seen beyond $5$\,d. While this period and radius dependence is consistent with tidal inspiral around evolving stars \citep[e.g.][]{barker_tidal_2020, chen_evolution_2023}, age and stellar radius remain degenerate in FLAME, with no corresponding trend in vertical kinematics.
\item Anticorrelated $[\mathrm{M/H}]$ and $[\alpha/\mathrm{Fe}]$ uncertainties in \textit{Gaia} DR4 GSP-Spec spectra, which we confirm against GALAH, APOGEE, and TRES, interact with metallicity selection to produce an artificial $\alpha$-enhancement in metal-rich hosts. Unless accounted for, this effect biases $[\alpha/\mathrm{Fe}]$-dependent birth radii inwards by 0.1--0.4\,kpc.
\end{enumerate}

Just as the apparent excess of hot Jupiters in local phase space overdensities largely reflects host youth rather than birth cluster dynamics \citep{kontiainen_hot_2025}, our results suggest that the inner disc birth radius trends of giant planet hosts are predominantly a consequence of host star metallicity and demographics mapped through the Galactic metallicity gradient. We find no strong evidence that giant planet occurrence is directly enhanced either by the higher gas surface densities of the inner disc or by outward radial migration.

\section*{Acknowledgements}
The author thanks Cathie Clarke, Vasily Belokurov, Dolev Bashi, Hanyuan Zhang, Simon Hodgkin, Richard Anslow, and the participants of the Panta Rhei workshop for insightful discussions. The author also thanks the UK Science and Technology Facilities Council (STFC) for a Ph.D. studentship via grant UKRI12576. This work has made use of data from the European Space Agency (ESA) mission \textit{Gaia} (\url{https://www.cosmos.esa.int/gaia}), processed by the \textit{Gaia} Data Processing and Analysis Consortium (DPAC, \url{https://www.cosmos.esa.int/web/gaia/dpac/consortium}). Funding for the DPAC has been provided by national institutions, in particular the institutions participating in the \textit{Gaia} Multilateral Agreement. This research has made use of the NASA Exoplanet Archive and the Exoplanet Follow-up Observation Program (ExoFOP), which are operated by the California Institute of Technology, under contract with the National Aeronautics and Space Administration under the Exoplanet Exploration Program. This work also made use of GALAH DR4 and APOGEE DR17. Claude Opus 5.5 (Anthropic) and Gemini 4 Neon (Google) were used for data retrieval, code development, and paper drafting. The author takes full responsibility for the content of the manuscript.

\section*{Data availability}
All survey and literature catalogues used in this work are publicly available. Derived data and reproduction scripts will be archived on Zenodo upon acceptance and are available from the author upon reasonable request in the interim.

\bibliographystyle{mnras}
\bibliography{references}

\appendix

\section{Birth radius relation and robustness tests}\label{app:robust}
Table~\ref{tab:lu24} lists the recalibrated GALAH DR4 birth radius knots used in equation~(\ref{eq:rb}). The matched guiding radius offsets in Section~\ref{sec:offsets} (Fig.~\ref{fig:rb}b) are unaffected by using $0.5$-Gyr age bins, tightening the CJ selection to $\mathcal{P}_{\rm exo}>0.5$ or $\mathcal{P}_{\rm exo}=1$, or restricting to evolved subgiant HJ hosts ($\log g_{\rm est}<4.20$).

\begin{figure}
\centering
\includegraphics[width=\columnwidth]{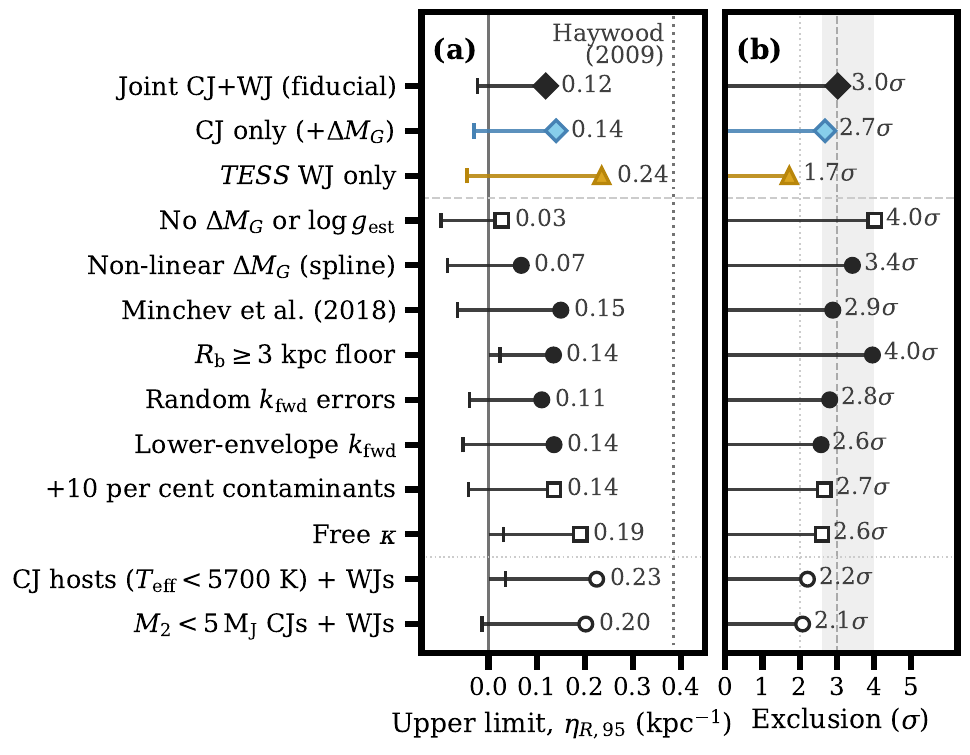}
\caption{Birth environment bounds from synthetic injections for the baseline and single-sample fits (top: joint black diamond, CJ blue diamond, and \textit{TESS} WJ yellow triangle), full-sample stress tests (middle), and reduced subsets (bottom: open circles). In the middle group, filled circles show selection-corrected $\kappa=0$ variants, while open squares show the uncorrected, contaminant, and free-$\kappa$ tests (the contaminant test replaces 10 per cent of synthetic CJs with $\eta_R=0$ draws). (a) Age-error-corrected estimates $\hat{\eta}_R$ (vertical ticks) and 95 per cent upper limits $\eta_{R,95}$ (bars from $\min(0,\hat{\eta}_R)$), compared to $\eta_R=0.38\,\mathrm{kpc}^{-1}$ \citep[][dotted line]{haywood_correlation_2009}. (b) Exclusion significance $Z$ (Section~\ref{sec:ageerr}), with the grey band showing the $2.6$--$4.0\sigma$ range of selection-corrected $\kappa=0$ variants and lines at $2\sigma$ (dotted) and $3\sigma$ (dashed).}
\label{fig:rob}
\end{figure}

Figure~\ref{fig:rob} summarizes our birth environment bounds for the $P\ge300$\,d, non-null $\mathcal{P}_{\rm exo}$ CJ baseline ($n=482$), \textit{TESS} WJs, and systematic stress tests. Before age-error correction, the linear age fit gives $\mathrm{d}\ln f/\mathrm{d}\tau_{\rm FLAME}=-0.021\pm0.025$\,Gyr$^{-1}$, which we divide by its injection attenuation factor of $0.48$ to obtain $\mathrm{d}\ln f/\mathrm{d}\tau_{\rm true}=-0.044\pm0.051$\,Gyr$^{-1}$. Fitting directly against $R_{\rm b}([\mathrm{Fe/H}],\tau)$ from Table~\ref{tab:lu24} gives $\eta_{R,{\rm obs}}=-0.013\pm0.038\,\mathrm{kpc}^{-1}$, whereas an injected $\eta_R=0.38\,\mathrm{kpc}^{-1}$ signal is recovered as $\eta_{R,{\rm rec}}(0.38)=+0.168\pm0.060\,\mathrm{kpc}^{-1}$. This attenuation is stronger than in the linear fit due to the non-linear age--$R_{\rm b}$ mapping in equation~(\ref{eq:rb}) and partial absorption of true age trends by the $\Delta M_G$ and $\log g_{\rm est}$ selection terms.

To obtain $\hat{\eta}_R=-0.023\pm0.086\,\mathrm{kpc}^{-1}$ in Table~\ref{tab:channels}, we fit a linear response $\eta_{R,{\rm rec}}(\eta_R)=c_0+s\,\eta_R$ over injected $\eta_R\in\{0,0.19,0.38\}\,\mathrm{kpc}^{-1}$ ($s=0.446$, $c_0=-0.002\,\mathrm{kpc}^{-1}$) and evaluate $\hat{\eta}_R=(\eta_{R,{\rm obs}}-c_0)/s$. The injection scatter $\sigma_{\rm rec}(0.38)=0.060\,\mathrm{kpc}^{-1}$ exceeds the observed fit error ($0.038\,\mathrm{kpc}^{-1}$), both because steep inner disc weighting concentrates synthetic hosts in the sparser old-star tail and because it incorporates the variation from drawing different true ages in each realization. Our $3.0\sigma$ exclusion is therefore more conservative than dividing $(0.38-\hat{\eta}_R)$ by the de-attenuated fit uncertainty alone ($0.086\,\mathrm{kpc}^{-1}$). Of 500 synthetic $\eta_R=0.38\,\mathrm{kpc}^{-1}$ realizations, 1, 15, and 8 fall at or below $\eta_{R,{\rm obs}}$ for CJs alone, \textit{TESS} WJs, and sub-$5\,\mathrm{M_J}$ CJs combined with \textit{TESS} WJs, respectively.

Across all selection-corrected full-sample tests with fixed $\kappa=0$, the joint exclusion remains within $2.6$--$4.0\sigma$ ($\eta_{R,95}=0.07$--$0.15\,\mathrm{kpc}^{-1}$; Fig.~\ref{fig:rob}). Our joint limits stay within $\eta_{R,95}=0.07$--$0.14\,\mathrm{kpc}^{-1}$ ($2.9$--$3.4\sigma$) across alternative turn-off controls (fitting separate $\Delta M_G$ slopes below and above $5700$\,K, restricting $\Delta M_G$ to $T_{\rm eff}>5700$\,K, adding a quadratic or two-knot natural-spline $\Delta M_G$ term, applying hard cuts above the main-sequence ridge, or refitting the ridge in colour and $[\mathrm{Fe/H}]$), and remain at $3.1\sigma$ when restricting CJs to $M_2<8\,\mathrm{M_J}$ ($n=302$). Similarly, adopting alternative birth radius histories (\citealt{minchev_estimating_2018}; a flatter gradient reaching $-0.10$\,dex\,kpc$^{-1}$; or, for CJs alone, the original \citealt{lu_there_2024} and \citealt{ratcliffe_unveiling_2023} relations with $R_{\rm b}\ge0$) gives exclusions of $2.9$--$3.4\sigma$, while imposing an inner bar floor at $R_{\rm b}\ge3$\,kpc tightens the exclusion to $4.0\sigma$ by reducing injection scatter. An enhancement following a peaked molecular ring at $R_{\rm b}=4$\,kpc with a fivefold contrast over $R_0=8.2$\,kpc \citep{haywood_correlation_2009} is excluded at $2.9$--$3.0\sigma$ for Gaussian widths of $1.0$--$2.0$\,kpc ($3.4\sigma$ for a log-normal ring), and varying their inner disc rate or ring radius across the Section~\ref{sec:framework} range spans $2.3$--$3.7\sigma$.

The joint bound is likewise unaffected by extending the \textit{TESS} window to $10$--$150$\,d, matching \textit{TESS} controls empirically in $|\beta_{\rm ecl}|$, restricting CJs to $\mathcal{P}_{\rm exo}>0.5$ or $\mathcal{P}_{\rm exo}=1$, excluding the four CJ hosts with single-star $\mathrm{RUWE}>1.4$ or the four with $R_{\rm b}<0$, fixing $\alpha=1$, or scaling the DR4 astrometric threshold by up to a factor of two. Restricting CJs to the 416 primary \texttt{Orbital} solutions or the 436 hosts with astrometric significance $\ge5$ tightens the bound to $\eta_{R,95}=0.05$--$0.07\,\mathrm{kpc}^{-1}$ ($3.4\sigma$). Leaving unconfirmed \textit{TESS} TOIs unweighted, injecting their 21 per cent residual false-positive rate, or restricting to the 40 confirmed \textit{TESS} WJs leaves the joint limit virtually unchanged ($\eta_{R,95}=0.11$--$0.12\,\mathrm{kpc}^{-1}$, $2.7$--$2.9\sigma$), as does propagating GSP-Spec $[\mathrm{M/H}]$ scatter (${\approx}0.13$\,dex) or $0.06$\,dex of intrinsic ISM scatter ($2.8$--$3.1\sigma$).

Finally, confirmed $P=5$--$10$\,d HJs ($n=78$, with $\log g_{\rm est}$) show no inner disc excess ($\eta_{R,95}=0.20\,\mathrm{kpc}^{-1}$, $1.6\sigma$), but are excluded from our primary bound due to heterogeneous RV selection. For HJ hosts, median $v_{\rm broad}$ remains at $8$--$10$\,km\,s$^{-1}$ at $P<3$\,d vs ${\sim}10.5$\,km\,s$^{-1}$ at $5$--$10$\,d, showing that rapid rotation does not drive the steep short-period age slope. Including $\log g_{\rm est}$ in \textit{TESS} WJs shifts $\gamma$ by less than $1\sigma$ (from $-0.080\pm0.057$ to $-0.053\pm0.074$\,Gyr$^{-1}$).

\begin{table}
\centering
\caption{Recalibrated GALAH DR4 birth radius relation for equation~(\ref{eq:rb}), interpolated linearly in age $\tau$ and clipped to $\tau=1.75$--13.25\,Gyr.}
\label{tab:lu24}
\setlength\tabcolsep{4pt}
\begin{tabular}{cccccc}
\toprule
$\tau$ & $[\mathrm{Fe/H}]_{\rm c}$ & $\nabla[\mathrm{Fe/H}]$ & $\tau$ & $[\mathrm{Fe/H}]_{\rm c}$ & $\nabla[\mathrm{Fe/H}]$ \\
(Gyr) & (dex) & (dex\,kpc$^{-1}$) & (Gyr) & (dex) & (dex\,kpc$^{-1}$) \\
\midrule
1.75 & 0.607 & $-0.0700$ & 7.75 & 0.578 & $-0.1489$ \\
2.25 & 0.581 & $-0.0695$ & 8.25 & 0.573 & $-0.1500$ \\
2.75 & 0.578 & $-0.0699$ & 8.75 & 0.562 & $-0.1498$ \\
3.25 & 0.578 & $-0.0734$ & 9.25 & 0.541 & $-0.1449$ \\
3.75 & 0.578 & $-0.0813$ & 9.75 & 0.508 & $-0.1389$ \\
4.25 & 0.578 & $-0.0907$ & 10.25 & 0.480 & $-0.1307$ \\
4.75 & 0.578 & $-0.1013$ & 10.75 & 0.428 & $-0.1185$ \\
5.25 & 0.578 & $-0.1127$ & 11.25 & 0.389 & $-0.1044$ \\
5.75 & 0.578 & $-0.1247$ & 11.75 & 0.336 & $-0.0962$ \\
6.25 & 0.578 & $-0.1326$ & 12.25 & 0.336 & $-0.0921$ \\
6.75 & 0.578 & $-0.1393$ & 12.75 & 0.262 & $-0.0938$ \\
7.25 & 0.578 & $-0.1446$ & 13.25 & 0.195 & $-0.0916$ \\
\bottomrule
\end{tabular}
\end{table}

\section{Validation of \textit{Gaia} DR4 FLAME dwarf ages}\label{app:flame}

\begin{figure*}
\centering
\includegraphics[width=\textwidth]{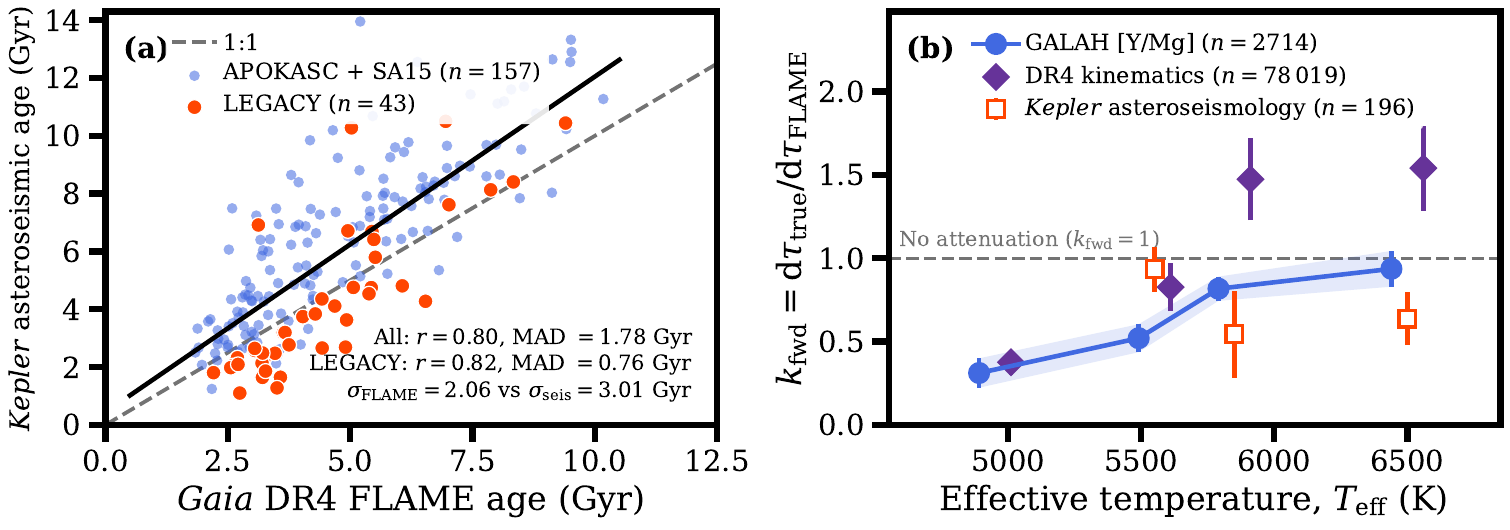}
\caption{(a) \textit{Kepler} asteroseismic age vs \textit{Gaia} DR4 FLAME age for 200 dwarfs ($\log g>3.9$, $\mathrm{RUWE}<1.4$). The solid line shows a linear fit ($k=1.16\pm0.08$, or $1.30\pm0.10$ at fixed $[\mathrm{Fe/H}]$ and $\ln M_*$). (b) Forward age-calibration slope $k_{\rm fwd}(T_{\rm eff})=\mathrm{d}\tau_{\rm true}/\mathrm{d}\tau_{\rm FLAME}$ at fixed $[\mathrm{Fe/H}]$ and $\ln M_*$ from GALAH DR4 $[\mathrm{Y/Mg}]$ (baseline, shaded $1\sigma$ band), DR4 kinematics, and \textit{Kepler} asteroseismology ($T_{\rm eff}\ge5400$\,K), with $1\sigma$ errors.}
\label{fig:flame}
\end{figure*}

We calibrate the forward age-calibration slope $k_{\rm fwd}=\mathrm{d}\tau_{\rm true}/\mathrm{d}\tau_{\rm FLAME}$ in four temperature bins over 4500--5400, 5400--5700, 5700--6000, and 6000--7000\,K using three independent benchmarks (Fig.~\ref{fig:flame}):
\begin{enumerate}
\item \textit{Chemical clocks.} Cross-matching DR4 controls with GALAH DR4 $[\mathrm{Y/Mg}]$ \citep{nissen_high-precision_2015, feltzing_metallicity_2017, casali_tracing_2025} gives 2714 dwarfs and 485 subgiants. Since $\mathrm{d}[\mathrm{Y/Mg}]/\mathrm{d}\tau_{\rm FLAME} = (\mathrm{d}[\mathrm{Y/Mg}]/\mathrm{d}\tau_{\rm true})\,k_{\rm fwd}$, dividing the dwarf $[\mathrm{Y/Mg}]$--$\tau_{\rm FLAME}$ slope at fixed $([\mathrm{Fe/H}],\ln M_*)$ by the GALAH subgiant slope ($-0.0356$\,dex\,Gyr$^{-1}$, $n=92\,869$ subgiants) gives $k_{\rm fwd}$ knots of $0.31\pm0.09$, $0.52\pm0.08$, $0.82\pm0.07$, and $0.94\pm0.11$ across the four bins. As $[\mathrm{Y/Mg}]$--age relations vary with metallicity and birth radius, we cross-check against two non-chemical benchmarks.
\item \textit{Vertical kinematics.} Under disc vertical heating, the age--velocity dispersion relation (AVR) implies $J_z\propto \tau^{2\eta_{\rm AVR}}$ \citep{nordstrom_geneva-copenhagen_2004, ting_vertical_2019, bird_inside_2021}, so $\mathrm{d}\ln J_z/\mathrm{d}\ln\tau=2\eta_{\rm AVR}$ is independent of mean age. Dividing the dwarf $\ln J_z$--$\ln\tau_{\rm FLAME}$ slope for 78\,019 DR4 controls ($|[\mathrm{Fe/H}]|<0.4$) at fixed $([\mathrm{Fe/H}],\ln M_*)$ by the overlapping GALAH subgiant slope ($2\eta_{\rm AVR}=0.83\pm0.14$) gives $k_{\rm fwd}=0.38\pm0.07$, $0.83\pm0.14$, $1.47\pm0.25$, and $1.54\pm0.26$. Values above 5700\,K exceed unity due to prior compression in F/G FLAME ages and the 16.5 per cent AVR normalization uncertainty, while the 4500--5400\,K bin confirms strong K-dwarf dilution. Higher F/G $k_{\rm fwd}$ values would only tighten our exclusion, making the $[\mathrm{Y/Mg}]$ baseline conservative.
\item \textit{Kepler asteroseismology.} Of 461 stars from \citet[][SA15]{silva_aguirre_ages_2015}, LEGACY \citep{silva_aguirre_standing_2017}, and APOKASC \citep{serenelli_first_2017}, 200 match DR4 with $\mathrm{RUWE}<1.4$, $\log g>3.9$, and FLAME ages ($196$ at $T_{\rm eff}\ge5400$\,K). FLAME ages correlate closely with asteroseismic ages (Fig.~\ref{fig:flame}a; $r=0.80$, median absolute deviation $\mathrm{MAD}=1.78$\,Gyr), although prior compression narrows their dispersion ($2.06$ vs $3.01$\,Gyr), whereas spectroscopic FLAME ages perform poorly ($r=0.36$, $\mathrm{MAD}=3.24$\,Gyr). Conditional asteroseismic scatter at fixed $(\tau_{\rm FLAME},[\mathrm{Fe/H}],\ln M_*)$ is $1.1$--$1.6$\,Gyr over $5400$--$6800$\,K, and the three hotter bins give $k_{\rm fwd}=0.93\pm0.13$, $0.54\pm0.26$, and $0.64\pm0.16$.
\end{enumerate}

Both the $[\mathrm{Y/Mg}]$ and vertical-kinematic benchmarks confirm strong K-dwarf dilution ($k_{\rm fwd}\approx0.31$--$0.38$), while all three scatter by up to a factor of ${\sim}2$ in the hotter bins. Propagating $[\mathrm{Y/Mg}]$ knot errors across 500 injections raises $\sigma_{\rm rec}(0.38)$ from $0.060$ to $0.063\,\mathrm{kpc}^{-1}$ ($2.8\sigma$), while the lower envelope of all three benchmarks ($0.23$, $0.51$, $0.54$, $0.58$) still gives a $2.6\sigma$ exclusion (Fig.~\ref{fig:rob}).

In the injection tests of Section~\ref{sec:ageerr}, we generate 500 synthetic Poisson data sets per injected $\eta_R$, with drawn true ages truncated between $0.1$\,Gyr and the main-sequence lifetime up to $13.5$\,Gyr (or $\tau_{\rm FLAME}$ if larger) and clipped to Table~\ref{tab:lu24} ($1.75$--$13.25$\,Gyr) in equation~(\ref{eq:rb}). We calibrate $\sigma_{\rm cond}(T_{\rm eff})$ over 1.1--2.6\,Gyr from F to K dwarfs so that the CJ control true-age spread ($\sigma=2.76$\,Gyr) matches GALAH subgiants ($2.69$\,Gyr) and \textit{Kepler} dwarfs ($3.01$\,Gyr).

\section{\textit{Gaia} DR4 GSP-Spec abundances}\label{app:gspspec}

\subsection{Metallicity scale of calibrated [M/H]}\label{app:metal}
As equation~(\ref{eq:rb}) is calibrated on GALAH $[\mathrm{Fe/H}]$, we adopt calibrated GSP-Spec $[\mathrm{M/H}]$ as $[\mathrm{Fe/H}]$ (Section~\ref{sec:samples}), a choice supported by two overlap tests. First, measuring the slope of $[\mathrm{M/H}]_{\rm GSP}-[\mathrm{Fe/H}]_{\rm ext}$ against external $[\alpha/\mathrm{Fe}]$ at fixed $([\mathrm{Fe/H}]_{\rm ext},T_{\rm eff})$ gives $+0.15\pm0.09$ for GALAH DR4 ($n=4762$) and $+0.17\pm0.05$ for APOGEE DR17 ($n=5088$), roughly a third of the $+0.49$ to $+0.57$ expected if $[\mathrm{M/H}]$ traced total $\alpha$-enhanced metallicity \citep{salaris_alpha-enhanced_1993} after accounting for external errors, indicating that calibrated $[\mathrm{M/H}]$ mostly tracks spectroscopic $[\mathrm{Fe/H}]$. Second, at fixed $([\mathrm{M/H}]_{\rm GSP},\ln M_*,T_{\rm eff})$, the age drift $\mathrm{d}([\mathrm{Fe/H}]_{\rm ext}-[\mathrm{M/H}]_{\rm GSP})/\mathrm{d}\tau_{\rm FLAME}$ is $-0.0001\pm0.0011$\,dex\,Gyr$^{-1}$ in GALAH (consistent with zero on our calibration scale) and $-0.0033\pm0.0008$\,dex\,Gyr$^{-1}$ in APOGEE. Correcting $[\mathrm{M/H}]$ for the APOGEE drift would shift $\eta_{R,{\rm obs}}$ by $+0.015\,\mathrm{kpc}^{-1}$ and weaken the joint exclusion to $2.6$--$2.8\sigma$ ($\eta_{R,95}\approx0.15\,\mathrm{kpc}^{-1}$), comparable to our other stress tests (Fig.~\ref{fig:rob}).

Finally, \citet{gaia_collaboration_gaia_2026-2} noted an artificial rise in GSP-Spec $[\mathrm{M/H}]$ with distance among late-K and early-M dwarfs (K6 and later, $T_{\rm eff}\lesssim4300$\,K), whereas F9--K3 dwarfs agree with SWEET-Cat within $0.04$\,dex at all distances. Our $T_{\rm eff}\ge4500$\,K cut removes these late-K and M dwarfs from both hosts and controls.

\subsection{Error-leakage simulations}\label{app:alpha_details}
In order to quantify the error leakage in Fig.~\ref{fig:alpha} and Section~\ref{sec:alpha}, we draw synthetic hosts from the 9654 GALAH and APOGEE overlap controls with probability $\propto\exp(b\,[\mathrm{Fe/H}]_{\rm ext})$ and zero intrinsic $[\alpha/\mathrm{Fe}]$ dependence, choosing $b$ to match the GSP-Spec $[\mathrm{M/H}]$ slope of the 284 \textit{TESS} $T<11.5$ HJ hosts. Pure $[\mathrm{Fe/H}]_{\rm ext}$ selection leaves mock hosts intrinsically $\alpha$-poor by $-0.011$, $-0.010$, and $-0.016$\,dex in the K-, G-, and F-star bins (dashed lines in Fig.~\ref{fig:alpha}), while anticorrelated GSP-Spec errors (full-sample Pearson $r=-0.58$, or $-0.55$ against external $[\mathrm{Mg/Fe}]$) add upward shifts of $+0.013$, $+0.020$, and $+0.046$\,dex (shaded bars), giving net measured excesses of $+0.001$, $+0.009$, and $+0.031$\,dex (computed before rounding). For DR4 CJs in the K-star bin, $+0.012$\,dex of error leakage cancels the $-0.011$\,dex true offset, predicting $+0.001\pm0.001$\,dex.

For the $\alpha$-preference test in Section~\ref{sec:alpha}, we reweight the overlap controls to match the \textit{TESS} $T_{\rm eff}$ distribution and fit the logistic slope $b_\alpha$ (change in HJ log-odds per dex of $[\alpha/\mathrm{Fe}]$ at fixed $[\mathrm{M/H}]$). Error leakage accounts for $+2.82\pm0.66$ ($+2.81$ when $G$-matched) of the observed $b_\alpha=+5.92\pm0.92$, leaving a $2.7\sigma$ residual of $+3.10\pm1.13$, or $b_\alpha/b_{\rm Fe}=0.50\pm0.18$ ($0.57$ when $G$-matched). If $\alpha$-elements act solely by increasing the total mass of refractory disc solids \citep{bitsch_influence_2020}, then $Z_{\rm sol}\propto 10^{[\mathrm{Fe/H}]}[(1-f_\alpha)+f_\alpha 10^{[\alpha/\mathrm{Fe}]}]$, so $b_\alpha/b_{\rm Fe}=f_\alpha$ near $[\alpha/\mathrm{Fe}]=0$. For solar abundances \citep{asplund_chemical_2009}, $f_\alpha=0.51$ for heavy elements alone ($\mathrm{Mg}$, $\mathrm{Si}$, and $\mathrm{Ca}$ relative to $\mathrm{Fe}$ and $\mathrm{Ni}$) and $0.66$ including oxygen in silicate oxides ($\mathrm{MgO}$, $\mathrm{SiO_2}$, and $\mathrm{CaO}$), broadly consistent with our residual HJ ratio.

\bsp
\label{lastpage}
\end{document}